\documentclass[letterpaper]{article} 
\usepackage{aaai2027}  
\usepackage[hyphens]{url}  
\usepackage{graphicx} 
\usepackage{natbib}  
\usepackage{caption} 
\usepackage{algorithm}
\usepackage{algorithmic}
\usepackage{amssymb}
\usepackage{amsthm}
\newtheorem{proposition}{Proposition}

\usepackage{newfloat}
\usepackage{listings}
\DeclareCaptionStyle{ruled}{labelfont=normalfont,labelsep=colon,strut=off} 
\floatstyle{ruled}
\newfloat{listing}{tb}{lst}{}
\floatname{listing}{Listing}

\usepackage{booktabs}

\title{GeoVerdict: Image Geolocalization as Dynamic Evidential Argumentation with Vision-Language Agents}
\author {
    Hongling Pan\textsuperscript{\rm 1\rm 6}\equalcontrib,
    Ruoxuan Wang\textsuperscript{\rm 1\rm 6}\equalcontrib,
    Hao Tong\textsuperscript{\rm 1\rm 6}\equalcontrib,
    Yuhui Lin\textsuperscript{\rm 4},
    Yuhang Zhao\textsuperscript{\rm 5},
    Kaidong Wu\textsuperscript{\rm 1\rm 5},
    Xiang Jing\textsuperscript{\rm 6},
    Ying Zhang\textsuperscript{\rm 1\rm 2\rm 3}\corresponding
}
\affiliations{
    \textsuperscript{\rm 1}Key Laboratory of High Confidence Software Technologies (Peking University), Ministry of Education, Beijing, 100871\\
    \textsuperscript{\rm 2}National Engineering Research Center of Software Engineering, Peking University, Beijing, 100871\\
    \textsuperscript{\rm 3}Beijing Tongming Lake Information Technology Application Innovation Center (TLAIC), 100176\\
    \textsuperscript{\rm 4}Qidi College, Tongji University, Shanghai, 200092 \quad
    \textsuperscript{\rm 5}Shuleader Corp, Beijing, 100080\\
    \textsuperscript{\rm 6}School of Software and Microelectronics, Peking University, Beijing, 102600\\

    \{hlpan25, wangrx24, ligtort\}@stu.pku.edu.cn, 2553725@tongji.edu.cn,  \{wukd94, jingxiang, zhang.ying\}@pku.edu.cn
}

\begin{document}

\maketitle

\begin{abstract}
Image geolocalization, inferring where a photograph was taken from its visual content alone, underpins news verification, open-source intelligence, and disaster response. The task is hardest on scenes with no landmark, where the answer must be assembled from small, scattered, and partly conflicting clues. Vision-language models (VLMs) process such scenes in a single inference pass: tiny clues go unnoticed, conflicts are never explicitly weighed, and an early wrong guess steers all later output. We propose \textbf{GeoVerdict}, a training-free framework that instead treats geolocalization as \emph{dynamic evidential argumentation}: observations extracted from magnified image regions serve as arguments that support or refute candidate locations and are ranked against one another when they clash. A location becomes the verdict only by surviving adjudication against every recorded counter-argument. A Cognitive State Graph records the arguments and their relations, and deterministic graph diagnostics route each \emph{open issue} that still blocks a verdict to the VLM agent equipped to resolve it. We further release \textbf{GeoVerdict-Bench}, a leakage-controlled benchmark of 400 landmark-free images with conflicting clues. On it, GeoVerdict lifts the 1-km accuracy of an open-source backbone from 0.5\% to 5.8\%, an $11.5\times$ gain and $3.2\times$ the accuracy of the strongest dedicated geolocalization baseline, and reaches 9.8\% with a stronger proprietary backbone; it also reduces geodesic error on 78.5\% of the images relative to direct prompting of the same backbone.
\end{abstract}

\begin{links}
    \link{Code and Dataset}{https://github.com/Interopia-lab/GeoVerdict}
\end{links}

\section{Introduction}
\label{sec:intro}

Where a photograph was taken is often the fact on which everything else depends: fact-checkers debunk a viral war photograph by showing that it was taken at a different place or time~\citep{Hays:2008:im2gps,talreja2026georc}. Such verification rests on image geolocalization, the task of inferring the capture location of an image from its visual content alone. Modern vision-language models (VLMs) locate famous landmarks reliably~\citep{qian2025earth}; the hard cases that matter in practice are ordinary streets with no landmark, where the answer must be pieced together from small, scattered, and partly conflicting clues.

Human experts solve such cases with a process, not a glance: they inspect dispersed clues one by one, keep several candidate locations alive at once, and revise or drop a hypothesis when new clues contradict it~\citep{talreja2026georc}. A VLM instead answers in a single pass: it commits to a location early, conditions everything that follows on that commitment, and defends its first guess with selectively quoted evidence~\citep{talreja2026georc}.

Each of these expert habits depends on an asset that no existing method maintains: a live record of which clue supports or contradicts which candidate. Without such a record, candidates cannot be tracked side by side, and a hypothesis cannot be revised the moment a clue turns against it. Retrieval and classification methods compress the evidence into embeddings and logits that can be neither inspected nor contested~\citep{Hays:2008:im2gps,jia2024g3,DBLP:journals/corr/WeyandKP16,clark2023where}. Generative VLMs~\citep{globe2025,wang2026gre,wu2026vision} and tool-using agentic systems~\citep{wang2025geovista,ji2026thinking,jia2026spotagent} do write observations out, but only as free-form text that never states which observation supports or refutes which candidate; the most salient clue may therefore dominate the decision, while an early hypothesis continues to steer the reasoning even after the accumulated evidence has turned against that hypothesis.

Turning the expert process into a working system raises three challenges. \textbf{(C1) Decisive clues are tiny:} the evidence separating two candidates is a bollard shape or two characters on a distant storefront, so informative regions must be actively found and magnified rather than left to a whole-image caption. \textbf{(C2) Conflicting clues must be adjudicated:} a road sign may pin down the province while the vegetation suggests another climate zone, so the system must know which observations bear on which candidate and, when two clash, which one to trust. \textbf{(C3) Early commitments must remain revocable:} experts narrow from country to street and climb back up when evidence overturns an earlier step, whereas one-shot generation never distinguishes a retracted claim from a standing one.

Our key idea is to recast image geolocalization as \emph{dynamic evidential argumentation}: maintain an explicit record of observations, candidate-location hypotheses, and the relations between them; treat the observations and hypotheses as arguments; and let their adjudication drive the process. The answer is then a \emph{verdict} rather than a guess: a candidate becomes the verdict only by surviving adjudication against every recorded counter-argument and is returned with its justifying evidence; when evidence or budget runs out first, the best current candidate is returned with an explicit flag. Argumentation theory supplies the relations this requires: attack~\citep{dung1995acceptability}, support~\citep{cayrol2005bipolar}, and preference~\citep{amgoud2002reasoning} are exactly what (C2) asks for, but classical argumentation evaluates a fixed argument set, whereas geolocalization must admit arguments that keep arriving and recompute conclusions whenever the evidence changes.

\textbf{GeoVerdict} realizes this recasting by dividing the work: neural agents generate the arguments, and a symbolic layer adjudicates them and directs what the agents examine next. The VLM agents magnify image regions to extract observations (C1) and propose candidate locations from country down to the specific site. A typed graph, the \emph{Cognitive State Graph} (CSG), records every observation and candidate together with the support, refutation, priority, and inheritance relations among them (C2). After every update, a deterministic procedure scans the graph for \emph{open issues} (conditions that still block a verdict) and routes each to the agent equipped to resolve it; because every candidate's standing is recomputed whenever the graph changes, a favored candidate is rejected as soon as stronger counter-argument appears (C3). All agents are role-prompted off-the-shelf VLMs, so the framework needs no training.

Measuring this reasoning requires a benchmark that shortcuts cannot pass: widely used test sets have been public for years and may overlap with VLM pretraining data~\citep{vo2017revisiting,qian2025earth,li2025pixels}, so we construct \textbf{GeoVerdict-Bench} from recent, web-deduplicated, landmark-free images whose answers must be assembled from fine-grained, partly conflicting evidence. On this benchmark the gains are largest where the task is hardest: GeoVerdict raises the street-level accuracy (Acc@$1$\,km) of an open-source backbone from 0.5\% to 5.8\% ($11.5\times$), attains $3.2\times$ the accuracy of the strongest dedicated baseline, and reaches 9.8\% with a stronger proprietary backbone; it also reduces geodesic error on 78.5\% of images.

Our main contributions are:
\begin{enumerate}
    \item \textbf{Formulation:} image geolocalization as dynamic evidential argumentation, to our knowledge the first geolocalization method to adjudicate visual evidence through explicit argumentation relations (support, refutation, priority).
    \item \textbf{Framework:} a training-free neuro-symbolic design in which VLM agents generate evidence and candidates while a typed graph with deterministic diagnostics makes adjudication inspectable and decisions revocable.
    \item \textbf{Benchmark:} GeoVerdict-Bench, 400 leakage-controlled, landmark-free images with conflicting clues, GPS coordinates, and five-level administrative labels.
    \item \textbf{Evidence:} $3.2\times$ the street-level accuracy of the strongest dedicated baseline and $11.5\times$ that of the same backbone under direct prompting, with ablations isolating (C1)--(C3) and external grounding.
\end{enumerate}

\begin{figure*}[t]
    \centering
    \includegraphics[width=\textwidth]{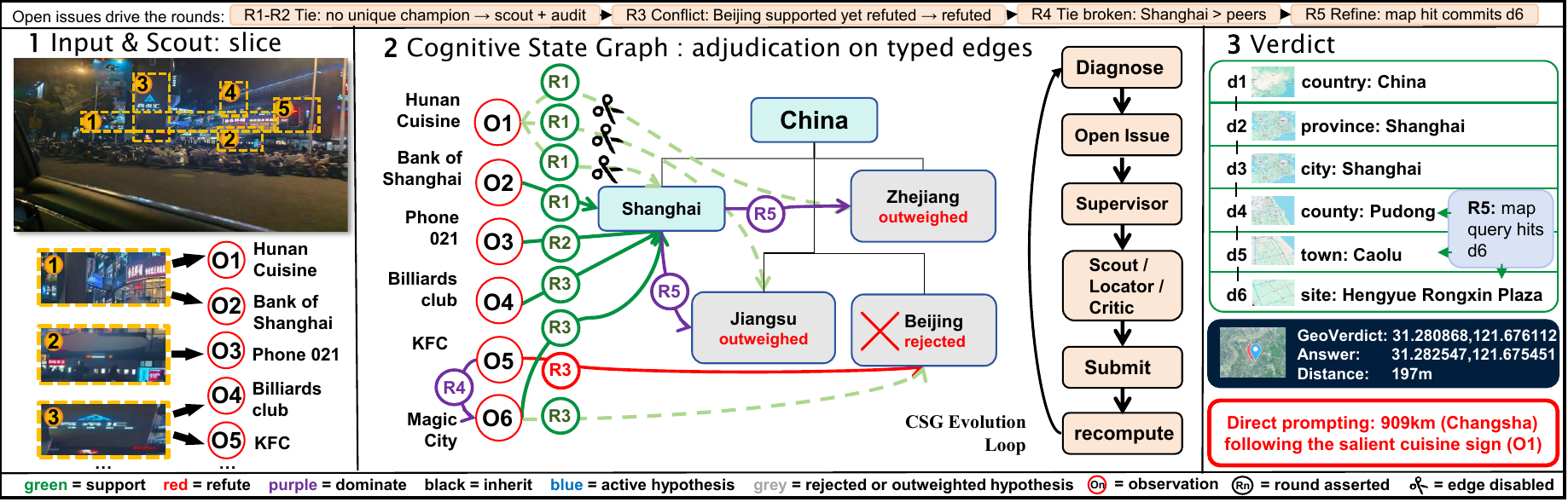}
    \caption{A real reasoning trajectory of GeoVerdict. Direct prompting follows the Hunan-cuisine sign to Changsha, 909\,km from the truth, whereas GeoVerdict never proposes Changsha as a candidate. GeoVerdict uses local slicing to magnify image regions and extract atomic observations. The Cognitive State Graph evolves: regional peers compete (Round 1), an audit disables non-discriminative support edges (Round 2), and a web-retrieved Beijing KFC decoy enters the graph but is refuted by an exact Shanghai billiards-club listing (Round 3). Priority edges resolve \textsc{Conflict} and \textsc{Tie} issues (Rounds 4--5), with the ``Magic City'' sign breaking the regional tie. GeoVerdict ultimately localizes the image in Shanghai, 0.20\,km from the truth (Final).}
    \label{fig:overview}
\end{figure*}

\section{Related Work}
\label{sec:related}

GeoVerdict draws on three bodies of work: dedicated geolocalization methods, tool-using agentic systems, and structured reasoning built on formal argumentation. We ask of each whether it maintains an inspectable, revisable record of which evidence bears on which candidate.

Prior geolocalization methods keep their reasoning state in forms that can be neither inspected nor revised. Retrieval methods match geo-tagged references~\citep{Hays:2008:im2gps,yang2021cross,zhu2022transgeo,wang2023finegrained,jia2024g3,chuzhoy2026pinpoint,le2026geosearch}, classification methods predict predefined cells~\citep{DBLP:journals/corr/WeyandKP16,seo2018cplanet,muller2018geolocation,pramanick2022where,clark2023where}, and CLIP-based methods align images with a location encoder~\citep{cepeda2023geoclip} or semantic geocells~\citep{haas2024pigeonpredictingimagegeolocations}; all compress the evidence into embeddings and logits. Recent VLM methods add retrieved coordinates, curated reasoning data, task-specific rewards, or adaptive reasoning depth~\citep{zhou2024img2loc,li2025georeasonergeolocalizationreasoningstreet,globe2025,wang2026gre,wu2026vision,jin2026geoagent}, but their state lives inside a generated sequence, so overlooked clues never trigger renewed inspection and conflicts may stay unresolved. GeoVerdict instead constructs and revises hierarchical candidates in an explicit evidence graph at inference time, without a reference index, spatial partition, or training.

Agentic systems support iterative tool use: GeoVista combines region zooming with web search~\citep{wang2025geovista}, SpotAgent follows a ReAct-style workflow~\citep{yao2023react,jia2026spotagent}, Thinking with Map verifies candidates against maps~\citep{ji2026thinking}, LocationAgent records exploration history~\citep{locationagent}, and GeoBayes updates candidate probabilities via Bayesian inference~\citep{geobayes}. However, their evidence is in free-form trajectories, leaving conflicts implicit and discarded hypotheses difficult to recover. GeoVerdict records atomic evidence in a typed graph and selects actions through deterministic graph diagnostics.

Structured reasoning and formal argumentation provide complementary foundations. Chain-, tree-, and graph-of-thought methods organize intermediate generation without assigning explicit evidential semantics to their nodes and edges~\citep{wei2022chain,yao2023tree,besta2024graph}. Formal argumentation defines attack, support, preference, and evidence relations~\citep{dung1995acceptability,cayrol2005bipolar,amgoud2002reasoning,oren2008semantics}, but generally assumes a given argument structure; LLM-based variants likewise focus on textual problems with predefined decision questions~\citep{Freedman_2025,cheng2026argre,cao2026adaptive}. GeoVerdict grounds arguments in visual observations and web evidence, using unresolved argumentation states to guide perception and search: argumentation becomes the control loop of multimodal inference.

\section{Methodology}
\label{sec:method}

GeoVerdict rests on a strict division of labor: neural agents contribute only local, auditable assertions (observations, candidate locations, and pairwise judgments), and whether a candidate stands, falls, or wins is computed deterministically from the assertions on record. 

\subsection{Framework Overview}
\label{subsec:overview}

Given an image \(I\), image geolocalization asks for the capture location \(\hat{L}\); GeoVerdict indexes locations hierarchically by depth \(d\in\{1,\dots,D_{\mathrm{tgt}}\}\) from country (depth~1) through province, city, county, and township to the specific site (depth~6), with \(D_{\mathrm{tgt}}=6\). Rather than mapping \(I\) to \(\hat{L}\) in one generation pass, GeoVerdict maintains an explicit reasoning state \(G_t\), a typed graph whose nodes, accumulated up to step \(t\), are of two kinds: \emph{observations}, atomic units of geographic evidence, and \emph{hypotheses}, candidate locations. The answer \(\hat{L}\) is read off the final state, built by three components: initialization seeds coarse hypotheses and extracts observations (Section~\ref{subsec:discovery}); the Cognitive State Graph organizes them and their relations (Section~\ref{subsec:csg}); open-issue-driven reasoning repeatedly diagnoses \emph{open issues} (graph conditions that block a verdict) and dispatches an agent to the highest-priority one until none remains or the budget runs out (Section~\ref{subsec:reasoning}).

Four agent roles, all role-prompted instances of the same backbone VLM, perform the neural work without task-specific training. The \emph{Scout} selects and magnifies image regions and extracts observations, never evaluating candidates. The \emph{Locator} proposes and refines candidate locations and links observations to them. The \emph{Critic} weighs conflicting observations or competing candidates. The \emph{Supervisor} selects the next actions from those enumerated by a deterministic routine for the diagnosed issue. Free-form generation is thus confined to bounded subtasks.

Figure~\ref{fig:overview} traces this section's running example, a street photograph taken in Shanghai; the reasoning turns on 21 observations, including a misleading Hunan-cuisine sign, a storefront number with the Shanghai area code 021, a KFC lookup that returns a Beijing branch as a decoy, and a billiards-club name that a map service resolves to one Shanghai address.

\subsection{Hypothesis Seeding and Local Slicing}
\label{subsec:discovery}

Reasoning starts from coarse hypotheses and candidate-independent observations. From a whole-image reading, the Scout finds macroscopic clues, with which the Locator seeds country-level hypotheses and provincial-level candidates beneath the leading country hypothesis: in the running example, China with Shanghai, Jiangsu, and Zhejiang beneath it. Seeding stops there; finer candidates are added only through evidence-guided refinement, and all seeds remain revocable.

The Scout then applies \emph{candidate-independent slicing} to recover the small, discriminative clues whole-image captioning loses (C1), such as road signs, license plates, storefront text, and vegetation. An off-the-shelf YOLO detector proposes candidate regions, and the Scout selects, merges, or supplements them, yielding \(K=5\) magnified image regions (Section~\ref{subsec:setup} reports the \(K\) sweep). Because the Scout does not receive the seeded hypotheses at this stage, the resulting observations are independent of any candidate. During subsequent reasoning, the Scout may initiate \emph{targeted slicing} to inspect regions that can discriminate among the hypotheses named by a diagnosed issue.

Each \emph{observation} is an atomic unit of geographic evidence obtained from either an image region or an external tool, which contains a visual clue, its semantic category, and the geographic constraint the clue implies; one running-example observation reads ``storefront phone number beginning with 021'' (clue), ``textual evidence'' (category), ``021 is the telephone area code of Shanghai'' (constraint). Categories come from a fixed 13-type taxonomy (the last a residual type). Atomicity makes adjudication possible: each observation can independently support or refute a candidate, and two can be weighed against each other without disturbing the rest.

\subsection{Cognitive State Graph}
\label{subsec:csg}

The Cognitive State Graph (CSG) is the explicit evidence record whose absence Section~\ref{sec:intro} identified. It is a typed argumentation graph whose nodes are observations and hypotheses and whose edges carry the relations of support, refutation, and priority, plus a hierarchical inheritance relation added because candidates refine one another level by level; Section~\ref{subsec:reasoning} defines how these relations yield a verdict.

Formally, the CSG at step \(t\) is a typed directed graph \(G_t=(V_t,E_t)\) with \(V_t=\mathcal{O}_t\cup\mathcal{H}_t\), where \(\mathcal{O}_t\) is the current observation set and \(\mathcal{H}_t\) the current hypothesis set. Each hypothesis \(h\) sits at a depth \(d(h)\) of the hierarchy and, except for a virtual root at depth~0 standing for the whole Earth, has a parent hypothesis one level coarser. Hypotheses that refine the same parent \(p\) at the same depth form a \emph{peer group} \(P(p,d)=\{h\in\mathcal{H}_t\mid \mathrm{parent}(h)=p,\, d(h)=d\}\), whose members are mutually exclusive answers to one question; only peers ever compete.

Edges make explicit the four relations that free-form text leaves implicit, as (C2) requires: \(E_t=E_{\mathrm{sup}}\cup E_{\mathrm{ref}}\cup E_{\mathrm{pri}}\cup E_{\mathrm{inh}}\). A \emph{support} edge \((o,h)\in E_{\mathrm{sup}}\) states that observation \(o\) provides evidence for hypothesis \(h\), and a \emph{refutation} edge \((o,h)\in E_{\mathrm{ref}}\) states that \(o\) contradicts \(h\); every hypothesis carries at least one support edge at creation, and we write \(\mathrm{Sup}(h)\) and \(\mathrm{Ref}(h)\) for the supporters and refuters of \(h\). In the running example, the 021 area code supports Shanghai and refutes the Beijing decoy, whose code would be 010. An \emph{inheritance} edge \((h_p,h_c)\in E_{\mathrm{inh}}\) records that the Locator derived child \(h_c\) from parent \(h_p\).

A \emph{priority} edge states that one node outweighs another, at either of two levels: \(E_{\mathrm{pri}}=E_{\mathrm{pri}}^{O}\cup E_{\mathrm{pri}}^{H}\). At the observation level, \(o_i\succ_O o_j\) means \(o_i\) is the more reliable or discriminative of the two and wins when they clash, as when the externally grounded billiards-club name outweighs the brand cue "KFC"; at the hypothesis level, \(h_i\succ_H h_j\) means peer hypothesis \(h_i\) is the stronger candidate on current evidence. Priority edges are pairwise judgments asserted incrementally by the Critic, so they may temporarily form cycles; the loop detects and repairs every cycle before a verdict is read (Section~\ref{subsec:reasoning}), and once no cycle remains, the transitive closures \(\succ_O^{+}\) and \(\succ_H^{+}\) are strict partial orders. Most pairs remain incomparable, deliberately: a total ranking would fabricate distinctions the recorded judgments do not contain, so the Critic orders only the pairs a diagnosed issue flags (Section~\ref{subsec:reasoning}).

Every edge is an agent assertion accompanied by a short written justification: the Locator asserts support and refutation edges, and the Critic asserts priority edges. These pairwise judgments can be audited individually, while contradictions resurface as cycles or unresolved conflicts.

\subsection{Open-Issue-Driven Reasoning}
\label{subsec:reasoning}

The reasoning loop turns the CSG into a decision procedure by recomputing, after every update, the status of each hypothesis and the issues that still block a verdict. Status computations read only the currently \emph{enabled} edges; an edge becomes disabled only through explicit retraction or the audit introduced below. Following preference-based argumentation~\citep{amgoud2002reasoning}, two symmetric notions settle how priority arbitrates support against refutation: a refutation \(o\in\mathrm{Ref}(h)\) is \emph{suppressed} if some support of \(h\) outweighs it under \(\succ_O^{+}\), and a support \(o\in\mathrm{Sup}(h)\) is \emph{suppressed} if some refuter outweighs it.  Each hypothesis holds one of three statuses: \emph{rejected} if no support survives (every support edge disabled or suppressed); \emph{active} if it is not rejected and every enabled refutation edge against it is suppressed; otherwise \emph{weakened}, facing an unsuppressed refutation while some support stands.

Within a peer group, an active hypothesis \(h^\ast\) is the \emph{champion} if \(h^\ast\succ_H^{+}h'\) for every other non-rejected member \(h'\); the virtual root is by convention the sole champion at depth~0. The \emph{champion chain} of \(G_t\) begins at the root and repeatedly descends to the unique champion of the current champion's child peer group, stopping as soon as no such champion exists. Champions are provisional, and their revocability answers (C3): because all statuses and champions are recomputed whenever the graph changes, new counter-argument can reject a standing champion, breaking the chain at that depth, reopening the peer group, and putting every candidate derived from the fallen champion back in question. We call this recompute-and-reopen behavior \emph{hierarchical hypothesis backtracking}, which the ablation in Section~\ref{subsec:ablation} removes.

A verdict requires the champion chain to reach depth \(D_{\mathrm{tgt}}\). Four \emph{open issue} types, collected in \(\mathcal{I}(G_t)\), enumerate the graph conditions that prevent it.
\begin{itemize}
    \item \textsc{Cycle}: a priority relation contains a directed cycle, so the recorded judgments contradict one another;
    \item \textsc{Conflict}: some hypothesis is weakened;
    \item \textsc{Tie}: a peer group with a non-rejected member lacks a unique active champion;
    \item \textsc{Refine}: the champion chain ends at a champion coarser than depth \(D_{\mathrm{tgt}}\) that has no non-rejected child.
\end{itemize}
All four are detected by graph operations alone and constitute \(\mathrm{Diagnose}\) in Algorithm~\ref{alg:reasoning}. Their fixed order is \textsc{Cycle} \(>\) \textsc{Conflict} \(>\) \textsc{Tie} \(>\) \textsc{Refine}: priority orders must be repaired before computing hypothesis status, selecting a champion, and extending its chain.

\begin{proposition}[Verdict readiness]
\label{prop:readiness}
If \(\mathcal{I}(G_t)=\varnothing\), then \(G_t\) contains a unique chain of active champions from the root to depth \(D_{\mathrm{tgt}}\).
\end{proposition}
The proposition certifies the four detectors are exhaustive: nothing besides a diagnosed issue can block a verdict, and a verdict read from an empty issue set is unique, supported at every level, and free of standing refutations under the recorded judgments. The guarantee is structural rather than factual: each judgment remains an agent assertion exposed for audit. The proof, an induction on depth using the absence of each issue type in turn, is in the supplementary material.

For the highest-priority issue, a deterministic graph-based routine enumerates the legal actions from a bounded repertoire, such as magnify a region, send a web or map query, assert or retract an edge, propose child candidates, or accept residual ambiguity, each bound to the role that executes it. The Supervisor selects among these actions, and the executing agent determines its instantiation. A \textsc{Cycle} admits a single legal action: the Critic retracts the priority judgment whose written justification it finds weakest, one edge per repair, so cycles clear after finitely many dispatches. A \textsc{Conflict} closes only through new priority judgments: the Locator gathers external evidence if needed, and the Critic then orders the unsuppressed refuter against each surviving supporter, so the issue ends in suppression, rejection, or retraction of a discredited edge. For a \textsc{Tie}, the Scout and Locator gather discriminative evidence before the Critic reweighs the peers; if repeated attempts fail, the Supervisor may accept residual ambiguity. On a \textsc{Refine}, the Locator proposes child candidates of the chain's terminal champion; when map grounding has already resolved an exact listing, the Locator commits the remaining fine levels at once. Validated findings from the action sequence \(A_t\) are committed as a local graph update \(G_{t+1}=\Phi(G_t,A_t)\).

Interleaved with issue handling, a Supervisor-initiated \textsc{Audit} re-validates recently committed nodes and edges against the constraints of Section~\ref{subsec:csg}, disabling malformed or non-discriminative assertions such as a support edge asserted identically for every peer. Disabled edges drop out of all status computations. \textsc{Audit} is an auxiliary dispatch rather than a member of \(\mathcal{I}(G_t)\); it introduces no new relation semantics, accounts for about a quarter of all dispatches (Section~\ref{subsec:analysis}) and are not charged against the round budget.

The loop terminates in one of three modes: when no open issue remains, it returns the champion chain to depth \(D_{\mathrm{tgt}}\) with its justifying evidence subgraph, the only mode claiming the guarantee of Proposition~\ref{prop:readiness}; when the Supervisor accepts residual ambiguity, the current chain is returned flagged as \emph{evidence-limited}; when the budget of \(T_{\max}\) issue rounds runs out (a \emph{round} groups the agent actions serving one dispatched issue), the best current candidate is returned flagged as \emph{budget-limited}. In every mode, when map grounding has resolved the terminal site to an exact listing, its coordinates are reported directly; otherwise the returned location text is geocoded under the same protocol as every baseline output (Section~\ref{subsec:setup}). Algorithm~\ref{alg:reasoning} summarizes the procedure.

\begin{algorithm}[t]
\caption{Open-issue-driven reasoning in GeoVerdict}
\label{alg:reasoning}
\begin{algorithmic}[1]
\REQUIRE image \(I\), target depth \(D_{\mathrm{tgt}}\), budget \(T_{\max}\)
\ENSURE location verdict \(\hat L\) with its evidence subgraph
 \STATE \(\mathcal H_0\leftarrow\mathrm{Init}(I)\)
        \COMMENT{Locator: coarse hypotheses}
 \STATE \(\mathcal R\leftarrow\mathrm{SelectRegions}(I)\);
        \(\mathcal O_0\leftarrow\mathrm{Discover}(I,\mathcal R)\)
        \COMMENT{Scout: candidate-independent slicing and extraction}
 \STATE \(G_0\leftarrow\) CSG over \(\mathcal O_0\) and
        \(\mathcal H_0\) \COMMENT{Locator: initial edges}
\FOR{\(t=0\) \TO \(T_{\max}-1\)}
    \STATE \(\mathcal I(G_t)\leftarrow\mathrm{Diagnose}(G_t)\) \COMMENT{graph checks only}
    \STATE \textbf{if} \(\mathcal I(G_t)=\varnothing\) \textbf{then break}
    \STATE \(\iota\leftarrow\) highest-priority issue in \(\mathcal I(G_t)\)
    \STATE \(\{a_t\}\leftarrow\mathrm{AgentAction}(G_t,\iota)\)
        \COMMENT{Supervisor dispatches Scout / Locator / Critic}
    \STATE \(G_{t+1}\leftarrow\Phi(G_t,\{a_t\})\) \COMMENT{commit validated findings}
\ENDFOR
\STATE \textbf{return} champion chain of the final graph and its evidence subgraph
\end{algorithmic}
\end{algorithm}

\section{The GeoVerdict-Bench Benchmark}
\label{sec:benchmark}

Existing benchmarks cannot isolate evidential reasoning from recognition and memorization: test sets such as Im2GPS3k and YFCC4k come from long-public Flickr collections, and VLMs locate their images far better than fresh ones, indicating pretraining overlap~\citep{vo2017revisiting,thomee2016yfcc100m,qian2025earth,li2025pixels}; their geographically distinctive scenes further reward landmark recall over weighing weak evidence. Reasoning-oriented efforts annotate expert reasoning chains ~\citep{talreja2026georc} or probe skill across geographic scales ~\citep{qian2025earth}; GeoVerdict-Bench complements them with leakage-controlled, landmark-free localization under naturally conflicting evidence.

GeoVerdict-Bench contains 400 recent, user-contributed, in-the-wild images collected across China from the Tuxun geolocation-game community (\url{https://tuxun.fun}). Inclusion is decided before any system is evaluated, using only observable scene properties: no image contains a famous landmark; every image offers several complementary cues (text, road infrastructure, storefronts, architecture, vegetation), none individually sufficient; and at least one cue is misleading or conflicts with the others. Candidate images are deduplicated against web image search, filtered for landmark-centric, duplicate, or uninformative cases, blurred for personally identifiable information, and stripped of all EXIF metadata, including GPS coordinates, so every method must work from the visual content alone. Because Tuxun hosts answer threads and several evaluated systems query external services at inference time, we audited all 6,872 structured map/web grounding records and query hints retained across the 800 selected GeoVerdict runs: no retained record contains \path{tuxun.fun} or another Tuxun answer/discussion URL. Provider result pages were not retained, so this establishes the absence of record-level contamination.

Each retained image is annotated with GPS coordinates and a five-level administrative hierarchy, independently verified by three authors; this annotation depth limits curation throughput and yields the 400-image scale, comparable to the 237-image original Im2GPS test set~\citep{Hays:2008:im2gps}. The 400 locations span 29 provincial-level and 141 prefecture-level divisions, forcing systems to separate many locations within one country.

\begin{table}[!t]
\centering
{\small
\setlength{\tabcolsep}{3pt}
\begin{tabular}{@{}lrrrrr@{}}
\toprule
\textbf{Method} & \textbf{1} & \textbf{25} & \textbf{200} & \textbf{750} & \textbf{2500} \\
\midrule
\multicolumn{6}{@{}l}{\textit{Open-source VLMs}} \\
gemma-4-26b-a4b-it & 0.0 & 12.3 & 32.3 & 58.0 & 98.5 \\
gemma-4-31b-it & 1.3 & 20.3 & 40.5 & 66.5 & \underline{99.8} \\
qwen3.6-35b-a3b & 0.5 & 21.8 & 40.8 & 70.5 & 99.3 \\
qwen3.6-27b & 0.5 & 24.0 & 44.5 & 73.3 & 99.5 \\
qwen3.5-122b-a10b & 1.3 & 24.8 & 47.0 & 71.8 & 99.0 \\
MiniMax-M3 & 1.5 & 24.0 & 47.8 & 73.3 & 99.5 \\
qwen3.5-397b-a17b & 1.8 & 21.0 & 40.3 & 67.3 & \textbf{100.0} \\
\midrule
\multicolumn{6}{@{}l}{\textit{Proprietary VLMs}} \\
qwen3.6-plus & 2.0 & 26.3 & 47.5 & 73.5 & \underline{99.8} \\
gpt-5.4 & 2.8 & 27.3 & 49.0 & 72.0 & 99.3 \\
gemini-3.1-pro & 3.5 & 33.3 & 52.0 & 75.8 & \textbf{100.0} \\
doubao-seed-2.0-pro & 3.5 & \underline{38.3} & 59.5 & 85.3 & \underline{99.8} \\
\midrule
\multicolumn{6}{@{}l}{\textit{Visual geolocalization methods}} \\
GeoCLIP (NeurIPS 2023) & 0.0 & 8.5 & 23.3 & 44.8 & 91.0 \\
Geo-R (AAAI 2026) & 0.0 & 9.5 & 28.0 & 62.5 & 99.3 \\
GeoReasoner (ICML 2024) & 0.3 & 13.5 & 32.5 & 55.8 & 95.0 \\
SpotAgent (KDD 2026) & 0.0 & 19.5 & 42.0 & 62.8 & 89.3 \\
GLOBE (NeurIPS 2025) & 0.8 & 19.5 & 43.5 & 68.8 & 95.8 \\
GeoSearch (SIGIR 2026) & 1.3 & 25.5 & 43.5 & 65.0 & 90.8 \\
GeoVista (arXiv 2025) & 1.8 & 27.8 & 48.3 & 68.5 & 92.5 \\
\midrule
\multicolumn{6}{@{}l}{\textbf{GeoVerdict (ours)}} \\
\quad w/ qwen3.6-35b-a3b & \underline{5.8} & 36.5 & \underline{61.8} & \underline{89.3} & \textbf{100.0} \\
\quad w/ doubao-seed-2.0-pro & \textbf{9.8} & \textbf{53.5} & \textbf{74.8} & \textbf{95.3} & \underline{99.8} \\
\bottomrule
\end{tabular}
}
\caption{Acc@$\tau$ (\%, $\uparrow$) on GeoVerdict-Bench (400 images): predictions within $\tau$\,km of the ground truth. Best bold, second-best underlined.}
\label{tab:main}
\end{table}

\section{Experiments}
\label{sec:experiments}

\subsection{Experimental Setup}
\label{subsec:setup}

\paragraph{Baselines.}
All baselines are re-evaluated on the complete 400-image GeoVerdict-Bench using official implementations, checkpoints, and recommended settings. We compare against open-source and proprietary VLMs under zero-shot direct prompting, and against dedicated visual geolocalization methods: GeoCLIP~\citep{cepeda2023geoclip}, Geo-R~\citep{wu2026vision}, GeoReasoner~\citep{li2025georeasonergeolocalizationreasoningstreet}, SpotAgent~\citep{jia2026spotagent}, GLOBE~\citep{globe2025}, GeoSearch~\citep{le2026geosearch}, and GeoVista~\citep{wang2025geovista}. Direct prompting instructs every VLM to name the most specific location it can defend and output best-guess coordinates, so fine-threshold comparisons are not artifacts of coarse textual answers. SpotAgent, GeoSearch, and GeoVista access web or map resources at inference time, as GeoVerdict does.

\paragraph{Evaluation.}
All methods are scored by geodesic distance: we report Acc@$\tau$, the percentage of predictions within \(\tau\in\{1,25,200,750,2500\}\)\,km of the ground truth. Textual outputs are geocoded with Nominatim via \texttt{geopy}; the 0.5\% of failed or ambiguous cases are resolved manually.

\paragraph{Implementation details.}
GeoVerdict is evaluated with the open-source qwen3.6-35b-a3b and the proprietary doubao-seed-2.0-pro. Within each configuration, all four agents share the same backbone, and the corresponding direct-prompting row in Table~\ref{tab:main} uses the identical model, so each pair of rows isolates the framework's contribution. Each agent receives a fixed role prompt, a structured output schema, and its tool interfaces. The issue budget is \(T_{\max}=10\) rounds per image and the Scout magnifies \(K=5\) regions; among \(K\in\{3,5,7\}\), \(K=5\) attains the lowest mean and median geodesic error. Each configuration is run once per image with temperature \(=0\), top-\(p=0.8\) (inert at zero temperature), and max\_tokens \(=16000\).

\subsection{Main Results}
\label{subsec:results}

\paragraph{Best at every threshold, largest gains at street level.}
With qwen3.6-35b-a3b, GeoVerdict outperforms GeoVista, the strongest visual geolocalization baseline, across 1--750\,km (Table~\ref{tab:main}). Its accuracy reaches $3.2\times$ GeoVista's at 1\,km (23 vs.\ 7 hits), compared with at most $1.3\times$ at coarser thresholds. Street-level localization is where multiple weak clues must be combined, so the outsized relative gain at 1\,km is the signature of evidence aggregation, not a stronger backbone.

\paragraph{The framework, not the backbone, drives the gains.}
Holding the backbone fixed, GeoVerdict improves over direct prompting with both Qwen and Doubao, achieving $11.5\times$ and $2.8\times$ their respective 1-km accuracies. A 35B open-source backbone under GeoVerdict even surpasses direct prompting of doubao-seed-2.0-pro, the strongest proprietary VLM we test, at four of five thresholds: consistent gains across two very different backbones point to the argumentation loop, not any single model's knowledge.

\paragraph{The improvement is broad, not outlier-driven.}
In a paired per-image comparison against direct prompting of the same Qwen backbone, GeoVerdict reduces geodesic error on 314 of 400 images (78.5\%, two-sided sign test $p<10^{-28}$), and the median per-image ratio of direct-prompting error to GeoVerdict error is $1.67$; 162 predictions move into a finer error bin (delimited by the thresholds of Table~\ref{tab:main}) and only 23 into a coarser one. Among the 118 direct predictions beyond 750\,km, 83 (70.3\%) are corrected into a finer bin: the framework overturns wrong answers rather than merely sharpening correct ones, as backtracking was designed to do.

\begin{table}[t]
\centering
{\small
\setlength{\tabcolsep}{3.5pt}
\begin{tabular}{@{}lrrrrr@{}}
\toprule
Variant & \textbf{1} & \textbf{25} & \textbf{200} & \textbf{750} & \textbf{2500} \\
\midrule
GeoVerdict & \textbf{5.8} & \textbf{36.5} & \textbf{61.8} & \textbf{89.3} & \textbf{100.0} \\
\quad w/o initial slicing (C1) & 2.3 & 23.0 & 47.8 & 76.8 & 99.8 \\
\quad w/o structured state (C2) & 4.5 & 28.0 & 51.3 & 77.8 & 99.3 \\
\quad w/o backtracking (C3) & 2.0 & 20.5 & 43.0 & 70.5 & 92.0 \\
\quad w/o external grounding & 1.5 & 25.0 & 49.0 & 77.5 & 99.8 \\
\quad w/o semantic \textsc{Audit} & 2.8 & 26.0 & 48.0 & 75.3 & 99.5 \\
\quad random legal Supervisor & 1.3 & 20.0 & 38.8 & 71.3 & 98.8 \\
\midrule
Direct prompting & 0.5 & 21.8 & 40.8 & 70.5 & 99.3 \\
\bottomrule
\end{tabular}
}
\caption{Ablations (qwen3.6-35b-a3b, all 400 images; Acc@$\tau$, \% $\uparrow$, $\tau$ in km); direct prompting from Table~\ref{tab:main}.}
\label{tab:ablation}
\end{table}

\subsection{Ablation Study}
\label{subsec:ablation}

The first three ablations each remove one mechanism associated with (C1)--(C3), with the backbone, external tools, and budget unchanged; a fourth removes the external tools. Two controls isolate the dispatch layer: one disables semantic \textsc{Audit} while retaining the LLM Supervisor, and the other retains \textsc{Audit} but samples uniformly from the same legal-action set instead of relying on the Supervisor (Table~\ref{tab:ablation}).

\paragraph{Without detector-assisted local slicing (C1).}
Replacing the five regions produced by initial candidate-independent slicing with one holistic image view, while retaining subsequent Scout-initiated targeted slicing and all other reasoning components, drops Acc@$1$\,km from 5.8\% to 2.3\% and Acc@$25$\,km from 36.5\% to 23.0\%;

\paragraph{Without structured evidential state (C2).}
Replacing the CSG with a text log of the same observations forces scheduling back onto the Supervisor's free choice, since open issues are defined on the graph. The agents still see every observation but lose the record of support, refutation, and priority. Retaining the CSG without issue-driven scheduling yields 27.3\% and 52.0\% at 25 and 200\,km, respectively, just 0.7 points from the text-log results.

\paragraph{Without hierarchical hypothesis backtracking (C3).}
Freezing committed branches, so the Locator cannot reopen an ancestor or sibling, causes the largest coarse-scale degradation; an early wrong coarse choice locks the downstream hierarchy onto the wrong branch, as (C3) anticipated.

\paragraph{Without external grounding.}
Disabling web search and map queries while keeping slicing, the CSG, and the loop still yields 1.5\% Acc@$1$\,km and 25.0\% Acc@$25$\,km, above direct prompting by 1.0 and 3.2 points: structured evidence management helps on its own, while external grounding resolves the finest ambiguities.

\paragraph{Without semantic \textsc{Audit}.}
Disabling the auxiliary edge-revalidation dispatch while leaving the LLM Supervisor and all other components unchanged reduces accuracy across all distance thresholds. Shared or weakly justified edges therefore do not merely add trace detail: revisiting them changes which candidates survive at both fine and regional scales.

\paragraph{Random legal Supervisor.}
Replacing the Supervisor's choice with a seeded uniform draw among the routine's executable legal actions, while retaining \textsc{Audit}, reduces accuracy across all five thresholds. This control trails the LLM Supervisor by 4.5--23.0 points through 750\,km and even falls below direct prompting at three thresholds. Constraining the action space is thus necessary but insufficient; choosing the useful legal action is itself load-bearing.

\paragraph{Reading the ordering.}
Among the mechanism-removal rows, the 1-km losses rank external grounding \(>\) backtracking \(>\) local slicing \(>\) structured state: street-level success hinges on precise external clues and undoing wrong early commitments, whereas regional accuracy depends on weighing recorded relations. Random legal selection produces the largest 200-km loss (23.0 points), and removing \textsc{Audit} costs 13.8 points there. Yet external grounding alone is insufficient: SpotAgent, GeoSearch, and GeoVista use external resources but reach at most 1.8\% at 1\,km (Table~\ref{tab:main}), so the gap lies in how retrieved evidence is adjudicated.

\subsection{Analysis}
\label{subsec:analysis}


\paragraph{Process statistics.}
The loop averages 9.27 and 9.33 rounds per image under the two backbones. \textsc{Tie} dominates the issue mix for qwen3.6-35b-a3b (55.6\%), whereas \textsc{Conflict} leads for doubao-seed-2.0-pro (37.3\%); \textsc{Audit} accounts for about a quarter of all dispatches, \textsc{Refine} for 4--5\%, and \textsc{Cycle} for at most 0.1\%. Of 400 Qwen runs, 68 ended with a verdict, 12 were evidence-limited, and 320 were budget-limited, with 25-km accuracies of 45.6\%, 50.0\%, and 34.1\%, respectively.

\paragraph{Transfer to MAPBench-V2.}
On 100 random test images from MAPBench-V2~\citep{ji2026thinking}, a benchmark not restricted to our landmark-free regime, GeoVerdict raises Acc@$1$\,km from 5\% to 22\% (qwen3.6-35b-a3b) and from 14\% to 30\% (doubao-seed-2.0-pro), with similar gains at 25\,km, smaller gains at 200--750\,km: the loop improves the hard part, choosing among nearby candidates.

\paragraph{Auditability.}
The evidence graph is a deliverable, not only a mechanism: all 400 final states contain non-empty graphs (32.9/33.3 nodes, 44.5/43.7 edges for the two backbones), and 99.8\%/99.9\% of edges carry a valid written justification. To verify correctness, two annotators audited 600 sampled edges (200 per relation type), agreeing on all judgments and finding 593 (98.8\%) factually correct.


\begin{table}[t]
\centering
{\small
\setlength{\tabcolsep}{3pt}
\begin{tabular*}{\columnwidth}{@{\extracolsep{\fill}}lrrr@{}}
\toprule
Method & Tokens & Acc@25 & Acc@200 \\
\midrule
GeoVista & 17K & 27.8 & 48.3 \\
Text log & 0.40M & 28.0 & 51.3 \\
Text log (extended) & 1.35M & 25.5 & 45.5 \\
GeoVista (multi-trajectory) & 1.35M & 30.3 & 55.8 \\
\textbf{GeoVerdict} & 1.33M & \textbf{36.5} & \textbf{61.8} \\
\bottomrule
\end{tabular*}}
\caption{Mean tokens per image (including \textsc{Audit}) and accuracy (\%) on GeoVerdict-Bench with Qwen.}
\label{tab:cost}
\end{table}

\paragraph{Cost.}
GeoVerdict consumes 1.33M and 1.66M backbone tokens per image, hundreds of times the cost of a single direct prompt and comparable to other tool-augmented agents; yet the gains are not merely bought with compute: GeoVerdict outperforms both multi-trajectory GeoVista and the extended text log at comparable token counts (Table~\ref{tab:cost}).

\paragraph{Error analysis.}
Of the 400 qwen3.6-35b-a3b predictions, 153 remain beyond 200\,km (none beyond 2500\,km). Among these, 130 runs exhausted the budget with issues still open, 216 issues in total (180 \textsc{Tie}, 30 \textsc{Refine}, 6 \textsc{Conflict}); residual failures thus stem from evidence that never separated the surviving candidates, not from wrong adjudication.

\section{Conclusion}
\label{sec:conclusion}

This paper recasts image geolocalization as dynamic evidential argumentation: observations and candidates serve as arguments, a symbolic layer adjudicates them, and the answer is the verdict that survives. GeoVerdict pairs one mechanism with each challenge (slicing for C1, the CSG for C2, backtracking for C3); on the leakage-controlled GeoVerdict-Bench it multiplies the street-level accuracy of its open-source backbone by 11.5 ($3.2\times$ the strongest dedicated baseline) and reduces error on 78.5\% of images. Two practical constraints ease over time: the million-token per-image cost, the only compute the training-free framework spends, falls as inference gets cheaper; and verdict quality, bounded by backbone perception, rises with each stronger VLM, swapped in without re-engineering.

\section*{Acknowledgments}


We thank the members of the Tuxun community for publicly sharing the photographs used in GeoVerdict-Bench. We also appreciate the anonymous reviewers for their constructive feedback and insightful suggestions, which helped strengthen our experimental evaluation and clarify the scope and limitations of our benchmark.

\bibliography{aaai2027}


\end{document}


\onecolumn
\supplementtitle
\raggedbottom
\captionsetup{font=small,labelfont=bf,skip=3pt}
\setcounter{topnumber}{4}
\setcounter{bottomnumber}{4}
\setcounter{totalnumber}{8}
\renewcommand{\topfraction}{0.95}
\renewcommand{\bottomfraction}{0.90}
\renewcommand{\textfraction}{0.05}
\renewcommand{\floatpagefraction}{0.78}
\setlength{\textfloatsep}{8pt plus 2pt minus 2pt}
\setlength{\floatsep}{7pt plus 2pt minus 2pt}
\setlength{\intextsep}{7pt plus 2pt minus 2pt}

\appendix
\setcounter{secnumdepth}{2}
\renewcommand{\thesection}{\Alph{section}}

\section{Additional Results}
\label{app:additional-results}

\begin{figure}[H]
    \centering
    \includegraphics[width=0.94\textwidth,height=0.31\textheight,keepaspectratio]{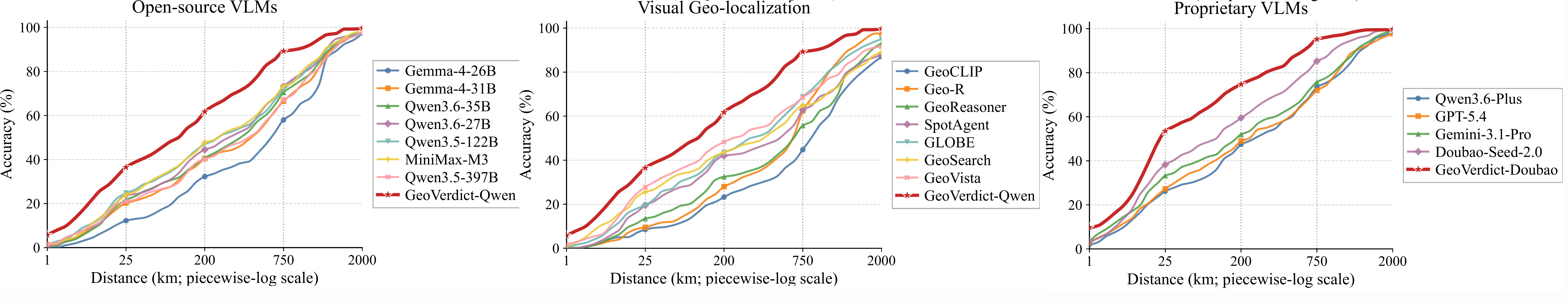}
    \caption{Accuracy as a function of the geodesic distance threshold through the 2500\,km evaluation threshold (piecewise-logarithmic axis) for open-source VLMs, visual geolocalization methods, and proprietary VLMs; higher curves are better. GeoVerdict--qwen and GeoVerdict--doubao use qwen3.6-35b-a3b and doubao-seed-2.0-pro, respectively}
    \label{fig:accuracy-curves}
\end{figure}

\paragraph{Accuracy curves.}
Figure~\ref{fig:accuracy-curves} plots accuracy as a continuous function of
the geodesic distance threshold for all evaluated systems, complementing the
fixed thresholds in the main-results table. The three panels show a
scale-dependent pattern rather than a uniform ranking. In the open-source VLM
panel, GeoVerdict--Qwen is among the strongest curves throughout the
fine-to-regional range and is clearly above direct Qwen at the strict
thresholds. In the visual-geolocalization panel, GeoVerdict--Qwen separates
most clearly from the dedicated baselines between roughly 25 and 750\,km,
although the curves are closer at the smallest threshold and again near the
upper end. In the proprietary-VLM panel, GeoVerdict--Doubao is the leading
curve over most of the plotted range, while GeoVerdict--Qwen remains above
the direct Qwen reference and several stronger proprietary baselines at the
fine and regional thresholds.

The largest practically meaningful separations therefore occur before the
curves reach the high-threshold ceiling, especially in the 25--750\,km
interval. This interval measures whether a prediction has been corrected to
the right city or nearby region, rather than merely landing somewhere in a
broadly plausible part of the country. At 2500\,km, most methods approach
90--100\% accuracy, so the curves necessarily compress and the threshold has
limited power to distinguish their reasoning quality. The figure is therefore
consistent with the proposed mechanism: initial slicing recovers small
textual, infrastructural, and storefront cues; the CSG preserves their
provenance and support/refutation relations; and Critic-based adjudication
and hierarchical backtracking help resolve nearby alternatives. 

\paragraph{Region-budget sensitivity.}
Table~\ref{tab:region-budget} reports the complete detector-assisted region-budget sensitivity analysis. The \(K=5\) row is the main configuration selected by mean and median geodesic error. It also gives the best Acc@\(\tau\) at every listed threshold: relative to \(K=3\), it improves by \(1.25\), \(6.75\), \(4.75\), \(6.00\), and \(0.25\) percentage points at \(1\), \(25\), \(200\), \(750\), and \(2500\)\,km, respectively. Relative to \(K=7\), the corresponding improvements are \(1.50\), \(6.00\), \(3.50\), \(5.25\), and \(0.50\) points. The largest differences occur at 25--750\,km, the range in which additional regions provide enough local evidence to distinguish competing hypotheses without the task having already collapsed to a broad-region match.

The comparison is non-monotonic: increasing the budget from three to five regions helps consistently, but increasing it from five to seven does not. This supports a finite-evidence interpretation of the detector budget. With too few regions, salient small cues such as signage or infrastructure may never enter the evidence pool; with too many, additional low-information or redundant crops increase perception and reasoning cost without adding a discriminative constraint, and can introduce more opportunities for weak or ambiguous assertions. Thus \(K=5\) is not presented as a universal optimum, but as the selected operating point for this benchmark: it provides the best observed accuracy among the tested budgets while retaining a bounded local-evidence workload. The sweep also shows that the qualitative conclusion is robust to this choice, since all three budgets remain far above direct Qwen prompting at the fine and regional thresholds.

\begin{table}[H]
\centering
\small
\renewcommand{\arraystretch}{1.06}
\setlength{\tabcolsep}{0pt}
\begin{tabular*}{0.84\textwidth}{@{\extracolsep{\fill}}lrrrrr@{}}
\toprule
Regions & 1\,km & 25\,km & 200\,km & 750\,km & 2500\,km \\
\midrule
\(K=3\) & 4.50 & 29.75 & 57.00 & 83.25 & 99.75 \\
\(K=5\) & \textbf{5.75} & \textbf{36.50} & \textbf{61.75} & \textbf{89.25} & \textbf{100.00} \\
\(K=7\) & 4.25 & 30.50 & 58.25 & 84.00 & 99.50 \\
\bottomrule
\end{tabular*}
\caption{Acc@\(\tau\) (\%) for all tried region budgets. Each row contains 400 completed predictions; missing or invalid predictions would count as misses.}
\label{tab:region-budget}
\end{table}

\begin{figure}[H]
    \centering
    \includegraphics[width=0.92\textwidth,height=0.30\textheight,keepaspectratio]{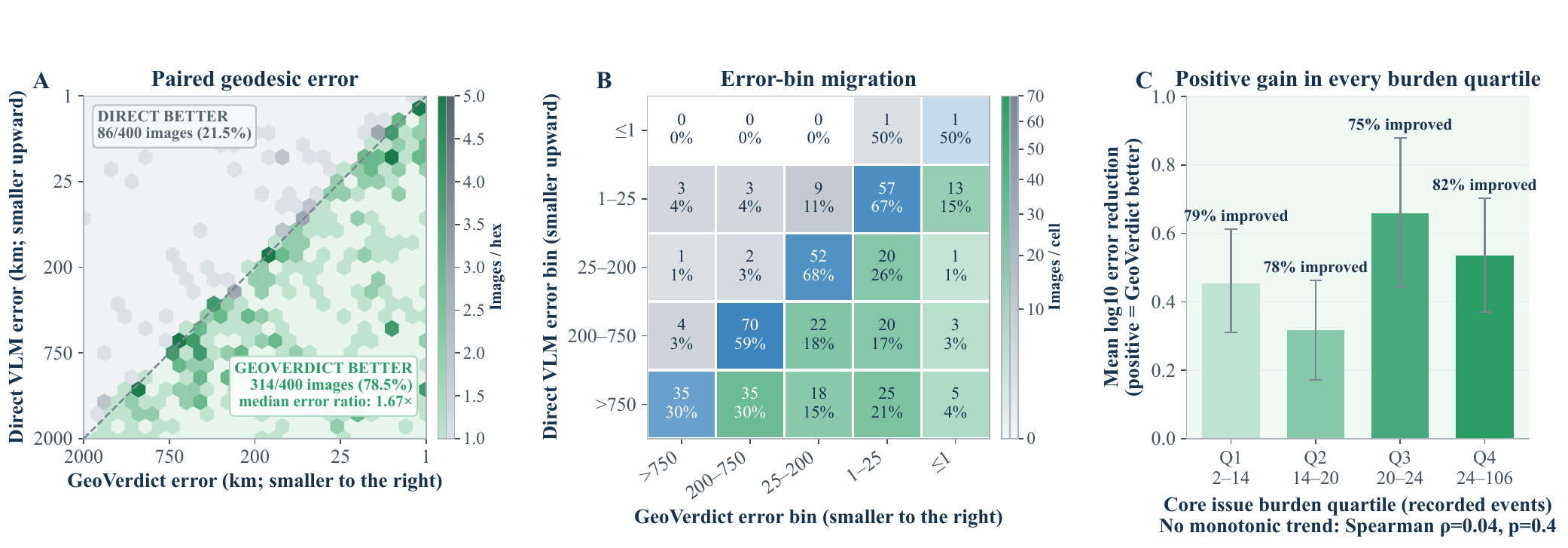}
    \caption{Paired per-image analysis against direct prompting with the same Qwen backbone. (a) Geodesic errors on an equal-quarter piecewise-log scale; points below the diagonal favor GeoVerdict. (b) Error-bin transitions, with color encoding image count and each cell reporting count and row percentage. (c) Log-error reduction stratified by open-issue burden, the number of diagnosed \textsc{Cycle}, \textsc{Conflict}, \textsc{Tie}, and \textsc{Refine} issues per image; bars show means and whiskers show bootstrap 95\% confidence intervals. GeoVerdict reduces geodesic error on 78.5\% of the 400 images.}
    \label{fig:error-migration}
\end{figure}

\paragraph{Paired per-image comparison.}
Figure~\ref{fig:error-migration} visualizes the paired per-image comparison against direct prompting of the same Qwen backbone that the main-results section of the main paper summarizes: GeoVerdict reduces geodesic error on 314 of 400 images (78.5\%) and moves 162 predictions into a finer error bin against 23 into a coarser one. Stratifying each image's log-error reduction by its open-issue burden, the number of issues diagnosed during its reasoning, yields positive mean gains in every burden quartile (0.32 to 0.66 log$_{10}$ units, 75--82\% of images improved) and no significant rank correlation (Spearman $\rho=0.042$, $p=0.402$): the gains persist across burden levels rather than concentrating in easy or hard cases.

\paragraph{Reasoning-process statistics.}
Table~\ref{tab:process} reports the full process statistics summarized in the
analysis section of the main paper. The two backbones use nearly the same
amount of control-loop budget: the mean number of issue rounds is 9.27 for
qwen3.6-35b-a3b and 9.33 for doubao-seed-2.0-pro, both close to the
ten-round limit. This shows that the reported gains are not obtained by one
backbone simply terminating much earlier; both configurations repeatedly
diagnose and service open issues. The larger mean number of agent actions
(13.3 and 13.5) reflects the fact that a round can contain several coordinated
operations, including same-round commits, auxiliary audits, and final
validation, rather than one model call being equivalent to one issue round.

\begin{table}[H]
\centering
\small
\renewcommand{\arraystretch}{1.04}
\setlength{\tabcolsep}{0pt}
\begin{tabular*}{0.76\textwidth}{@{\extracolsep{\fill}}lcc@{}}
\toprule
 & qwen3.6- & doubao-seed- \\
 & 35b-a3b & 2.0-pro \\
\midrule
Rounds & 9.27 & 9.33 \\
Agent actions per image & 13.3 & 13.5 \\
\midrule
\multicolumn{3}{l}{\textit{Share of dispatches / issues}} \\
\quad \textsc{Tie} & 55.6\% & 33.6\% \\
\quad \textsc{Conflict} & 15.6\% & 37.3\% \\
\quad \textsc{Audit} & 23.9\% & 25.1\% \\
\quad \textsc{Refine} & 4.9\% & 4.0\% \\
\quad \textsc{Cycle} & 0.1\% & 0.0\% \\
\midrule
Final-graph nodes & 32.9 & 33.3 \\
Final-graph edges & 44.5 & 43.7 \\
Justified edges & 99.8\% & 99.9\% \\
\bottomrule
\end{tabular*}
\caption{Reasoning-process statistics, reported as means over the 400 benchmark images per backbone. \textsc{Cycle}, \textsc{Conflict}, \textsc{Tie}, and \textsc{Refine} are verdict-blocking issue types; \textsc{Audit} denotes semantic edge revalidation. Justified edges are final-graph edges carrying a valid written justification.}
\label{tab:process}
\end{table}

The issue composition reveals a difference in the type of uncertainty faced
by the two backbones. For Qwen, \textsc{Tie} is the dominant condition
(55.6\%), indicating that the main bottleneck is separating surviving peer
hypotheses after the available observations have been collected. For Doubao,
\textsc{Conflict} is more frequent (37.3\% versus 15.6\% for Qwen), consistent
with a backbone that supplies stronger or more specific factual constraints
but consequently creates more occasions for those constraints to collide with
existing evidence. The complementary pattern does not imply that one
backbone reasons more: it indicates that the same graph controller exposes
different failure modes from the two evidence generators.

\textsc{Audit} accounts for roughly one quarter of dispatches in both
configurations. It is auxiliary rather than a verdict-blocking issue: the
Supervisor uses it to revalidate recently committed nodes and edges and to
disable shared or weakly discriminative support assertions before they distort
status computation. Its frequency, together with the dispatch ablation
reported below, shows that auditability is operationally involved in the
decision process rather than being a post-hoc formatting step. \textsc{Refine}
accounts for only 4--5\% of dispatches because a single grounded synthesis
can commit several remaining administrative levels at once. Finally,
\textsc{Cycle} occurs in at most 0.1\% of dispatches, suggesting that the
Critic's pairwise priority judgments are usually locally consistent and that
priority-cycle repair is a safeguard for rare cases rather than the dominant
source of inference cost.

The final graphs are also comparable in size, with about 33 nodes and 44
edges per image, and 99.8--99.9\% of edges carrying a valid written justification.
Thus the framework produces a similarly dense and highly documented evidential
state under both backbones, even though the unresolved issues differ. The
process statistics therefore support the paper's division of labor: the VLM
backbone determines which observations and conflicts enter the graph, while
the deterministic diagnostics and role-specific dispatch policy determine how
those issues are exposed, audited, and resolved.

\paragraph{Dispatch-layer ablations.}
Table~\ref{tab:dispatch-ablation} reports the two dispatch controls on the same fixed 400-image set as the main experiment. The no-\textsc{Audit} configuration retains the LLM Supervisor but disables semantic edge revalidation. The random-Supervisor configuration retains \textsc{Audit} and all other components, but uses seed 0 to sample uniformly from the legal actions enumerated at each step. A finalize action is not legal before at least one hypothesis exists. Thus neither control changes the backbone, five-region input, external tools, graph representation, backtracking policy, or ten-round issue budget.

\begin{table}[htbp]
\centering
\footnotesize
\setlength{\tabcolsep}{0pt}
\begin{tabular*}{\textwidth}{@{\extracolsep{\fill}}lrrrrr@{}}
\toprule
Configuration & 1\,km & 25\,km & 200\,km & 750\,km & 2500\,km \\
\midrule
GeoVerdict & 5.8 & 36.5 & 61.8 & 89.3 & 100.0 \\
w/o semantic \textsc{Audit} & 2.8 & 26.0 & 48.0 & 75.3 & 99.5 \\
Random legal Supervisor & 1.3 & 20.0 & 38.8 & 71.3 & 98.8 \\
\bottomrule
\end{tabular*}
\caption{Dispatch-layer ablations with qwen3.6-35b-a3b (Acc@$\tau$, \%). Each row contains one protocol-valid completed result for every one of the 400 benchmark images.}
\label{tab:dispatch-ablation}
\end{table}

Both components are load-bearing. Removing \textsc{Audit} loses 3.0, 10.5, 13.8, and 14.0 accuracy points at 1, 25, 200, and 750\,km. Uniform random legal selection loses 4.5, 16.5, 23.0, and 18.0 points at the same thresholds, showing that the planner's legality constraint does not substitute for informed prioritization. 

\paragraph{Transfer to MAPBench-V2.}
Table~\ref{tab:mapbench} gives the complete transfer results on the fixed
100-image MAPBench-V2-test subset.
MAPBench-V2 is a deliberately different test of transfer: unlike
GeoVerdict-Bench, it is not restricted to the landmark-free,
conflicting-evidence curation protocol. The gains therefore measure whether
the graph-and-dispatch procedure remains useful when the image distribution
and difficulty mix change, rather than whether it only fits the benchmark's
specific construction.

\begin{table}[htbp]
\centering
\footnotesize
\setlength{\tabcolsep}{0pt}
\begin{tabular*}{\textwidth}{@{\extracolsep{\fill}}p{0.38\textwidth}rrrrr@{}}
\toprule
Method & 1\,km & 25\,km & 200\,km & 750\,km & 2500\,km \\
\midrule
GeoVista & 2 & 24 & 33 & 50 & 93 \\
qwen3.6-35b-a3b & 5 & 29 & 38 & 58 & 100 \\
doubao-seed-2.0-pro & 14 & 45 & 53 & 69 & 100 \\
\textbf{GeoVerdict--qwen} & 22 & 40 & 41 & 59 & 98 \\
\textbf{GeoVerdict--doubao} & 30 & 58 & 60 & 72 & 99 \\
\bottomrule
\end{tabular*}
\caption{Acc@$\tau$ (\%) on 100 random MAPBench-V2-test images. GeoVerdict--qwen and GeoVerdict--doubao use qwen3.6-35b-a3b and doubao-seed-2.0-pro, respectively; missing predictions count as misses.}
\label{tab:mapbench}
\end{table}

The same-backbone comparison is positive at the strict thresholds for both
models. GeoVerdict--Qwen improves over direct Qwen by 17, 11, 3, and 1
percentage points at 1, 25, 200, and 750\,km, respectively, while
GeoVerdict--Doubao improves over direct Doubao by 16, 13, 7, and 3 points.
The largest transfer gains are therefore again concentrated at 1--25\,km,
where the system must choose among nearby candidates; they diminish at
200--750\,km and become slightly negative at 2500\,km (\(-2\) and \(-1\)
points). At the broadest threshold, the direct baselines already reach
100\%, leaving no room for improvement, whereas the small decrease for the
GeoVerdict rows is consistent with occasional over-specific or incorrectly
grounded predictions that would still have received broad-distance credit.

The comparison with GeoVista shows that this is not only a same-backbone
effect. GeoVerdict--Qwen exceeds GeoVista by 20, 16, 8, 9, and 5 points
across the five thresholds, and GeoVerdict--Doubao exceeds it by 28, 34, 27,
22, and 6 points. The advantage is strongest in the strict and intermediate
ranges, then narrows as all methods become broadly correct. The important replicated pattern is that
structured evidence accumulation helps most when the answer requires
nearby-candidate discrimination.

\FloatBarrier
\paragraph{Accuracy by Administrative Level.}
\label{app:per-level}
Table~\ref{tab:per-level} scores each prediction against the five-level
administrative labels of GeoVerdict-Bench, reporting the fraction of images
whose predicted division matches the ground truth at the province,
prefecture, and county level. Unlike the distance thresholds in the main
paper's main-results table, this view shows where in the hierarchy
predictions derail and thereby quantifies what hierarchical hypothesis
backtracking rescues. Province and
prefecture use all 400 images, whereas county accuracy uses the 304 examples
with a county/district label. Against its direct backbone, GeoVerdict's
largest Qwen gain occurs at province level (\(56.5-37.5=19.0\) points), while
its largest Doubao gain occurs at prefecture level (\(47.8-30.5=17.3\)
points).

\begin{table}[htbp]
\centering
\footnotesize
\setlength{\tabcolsep}{3pt}
\begin{tabular}{@{}p{0.48\columnwidth}ccc@{}}
\toprule
Method & Province & Prefecture & County \\
\midrule
\multicolumn{4}{c}{\textbf{Open-source VLMs}} \\
\midrule
gemma-4-26b-a4b-it & 26.8 & 8.0 & 3.3 \\
gemma-4-31b-it & 34.5 & 12.5 & 5.6 \\
qwen3.6-35b-a3b & 37.5 & 15.8 & 7.6 \\
qwen3.6-27b & 39.3 & 17.0 & 9.5 \\
qwen3.5-122b-a10b & 42.3 & 17.0 & 9.5 \\
MiniMax-M3 & 42.5 & 19.8 & 8.2 \\
qwen3.5-397b-a17b & 35.8 & 15.8 & 8.6 \\
\midrule
\multicolumn{4}{c}{\textbf{Visual Geolocalization Methods}} \\
\midrule
GeoCLIP & 20.0 & 6.5 & 2.6 \\
Geo-R & 19.5 & 7.8 & 2.6 \\
GeoReasoner & 23.8 & 3.0 & 0.7 \\
SpotAgent & 33.3 & 9.3 & 2.0 \\
GLOBE & 41.0 & 15.8 & 5.6 \\
GeoSearch & 40.0 & 21.5 & 9.9 \\
GeoVista & 45.8 & 18.3 & 6.9 \\
\textbf{GeoVerdict (qwen3.6-35b-a3b)} & \textbf{56.5} & \textbf{33.5} & \textbf{18.1} \\
\midrule
\multicolumn{4}{c}{\textbf{Proprietary VLMs}} \\
\midrule
qwen3.6-plus & 42.8 & 20.3 & 10.2 \\
gpt-5.4 & 42.8 & 22.0 & 14.1 \\
gemini-3.1-pro & 48.8 & 24.8 & 13.8 \\
doubao-seed-2.0-pro & 59.0 & 30.5 & 18.1 \\
\textbf{GeoVerdict (doubao-seed-2.0-pro)} & \textbf{73.3} & \textbf{47.8} & \textbf{25.3} \\
\bottomrule
\end{tabular}
\caption{Accuracy (\%) at each administrative level. Province- and prefecture-level numbers use all 400 images; county-level numbers use the 304 images whose administrative hierarchy includes a county level.}
\label{tab:per-level}
\end{table}

\FloatBarrier
\section{Proof of Verdict Readiness}
\label{app:formal-proof}

Proposition~1 assumes (i) a finite rooted geographic hierarchy with a fixed
target depth \(D_{\mathrm{tgt}}\), whose virtual root is by convention the sole
champion at depth~0; (ii) issue detectors implemented exactly as defined in the
main paper and run over the entire current graph after every update, reading
only valid (neither retracted nor invalidated) edges; and (iii) champion
selection only among non-rejected hypotheses. Observations keep provenance
links to their source image crops; the crops take no part in adjudication and
are not nodes of the graph. Under these definitions, the result establishes a
unique and complete champion chain to the configured target depth.

\paragraph{Proof.}
Assume \(\mathcal{I}(G_t)=\varnothing\). The absence of a \textsc{Cycle} issue makes the priority relations acyclic, so their transitive closures \(\succ_O^{+}\) and \(\succ_H^{+}\) are strict partial orders and every status and champion below is well defined. The absence of a \textsc{Conflict} issue means no hypothesis is weakened: a weakened hypothesis is by definition non-rejected and carries an unsuppressed refutation, which is exactly the \textsc{Conflict} condition. Every non-rejected hypothesis is therefore active. The absence of a \textsc{Tie} issue means every peer group containing a non-rejected member has a unique active champion.

Proceed by induction on depth. The champion chain starts at the virtual root, the sole champion at depth~0 by convention. Assume the chain is unique through depth \(d<D_{\mathrm{tgt}}\), with terminal champion \(h_d\). If \(h_d\) had no non-rejected child, the champion chain would end at a champion coarser than \(D_{\mathrm{tgt}}\) without a non-rejected child, and the detector would emit \textsc{Refine}, contradicting \(\mathcal{I}(G_t)=\varnothing\). Hence the child peer group of \(h_d\) contains a non-rejected member, and by the absence of \textsc{Tie} it has a unique active champion \(h_{d+1}\), extending the chain uniquely to depth \(d+1\). Finiteness of the hierarchy and the fixed target depth terminate the induction at \(D_{\mathrm{tgt}}\). Therefore the graph contains a unique chain of active champions from the root to the target depth. \(\square\)

\section{Benchmark Documentation}
\label{app:benchstats}
\label{app:data}

\begin{table}[htbp]
\centering
\footnotesize
\setlength{\tabcolsep}{0pt}
\begin{tabular*}{\textwidth}{@{\extracolsep{\fill}}lccc@{}}
\toprule
 & Im2GPS3k & YFCC4k & \textbf{Ours} \\
\midrule
Images & 2{,}997 & 4{,}536 & 400 \\
Fresh, deduplicated imagery & $\times$ & $\times$ & \checkmark \\
Reported pretraining leakage & Yes & Yes & None \\
Landmark-free curation & $\times$ & $\times$ & \checkmark \\
Conflicting-clue curation & $\times$ & $\times$ & \checkmark \\
GPS coordinates & \checkmark & \checkmark & \checkmark \\
Five-level admin.\ labels & $\times$ & $\times$ & \checkmark \\
\midrule
\multicolumn{4}{c}{\textit{GeoVerdict-Bench composition}} \\
\midrule
Distinct province-level regions & \multicolumn{3}{r}{29} \\
Distinct prefecture-level regions & \multicolumn{3}{r}{141} \\
Median resolution & \multicolumn{3}{r}{12.19\,MP (96.0\% $\geq$1\,MP)} \\
Unique coordinate pairs & \multicolumn{3}{r}{400 of 400} \\
\bottomrule
\end{tabular*}
\caption{Comparison of GeoVerdict-Bench with Im2GPS3k and
YFCC4k, together with summary statistics for our benchmark.
Leakage entries follow the published audits cited in the
benchmark section of the main paper (Qian et al.\ 2025; Li et
al.\ 2025).}
\label{tab:benchstats}
\end{table}

\paragraph{GeoVerdict-Bench.}
As discussed in the main paper, GeoVerdict-Bench is meant to isolate
evidential reasoning from shortcut-friendly recognition and memorization.
Table~\ref{tab:benchstats} therefore places it beside Im2GPS3k and YFCC4k to
make explicit the benchmark properties that matter for this paper's claims:
fresh and deduplicated imagery, no reported pretraining leakage, landmark-free
curation, conflicting-clue curation, and five-level administrative labels in
addition to GPS coordinates. The same table also summarizes the benchmark's
internal composition, showing that the released 400-image set spans 29
province-level and 141 prefecture-level regions, has unique coordinates for
every image, and remains high-resolution in nearly all cases. The submission
manifest is
\path{benchmark/GeoVerdict-Bench/GeoVerdict-Bench.csv}; each row records a
source image URL, latitude, longitude, province-level division,
prefecture-level division, county/district-level division,
township/subdistrict-level division, and a specific-site field. Image
inclusion is fixed before evaluation. The curation protocol removes famous
landmarks, duplicates, and visually uninformative cases, obscures sensitive
information, and strips all EXIF metadata, including GPS
coordinates, from every released image. EXIF removal can be verified by running
the released inspection utility over the image directory. At inference time,
the harness supplies only the image bytes and a non-semantic hashed identifier. 
The manifest URL, coordinates, administrative labels, and specific-site field
are retrieval or evaluation fields and are never included in an agent or
baseline prompt. All reported results use the same 400 identifiers, and a
missing, unparsable, out-of-range, or otherwise invalid coordinate remains in
the denominator and counts as a miss.

\paragraph{Construction and curation protocol.}
The initial pool contained 6,200 candidate images collected between
June 1, 2026 and June 30, 2026. Images were collected from publicly accessible
source pages on \texttt{tuxun.fun} using pre-specified query templates; the
complete query list, retrieval dates, and source-page identifiers are retained
in the curation worksheet.

Before any model evaluation, each candidate was compared against both the
candidate pool and public-web search results. Automatic deduplication jointly
considered visual similarity and physical geographic distance, with the latter
serving as the primary decision criterion. For each retained image, we computed
the distance to its geographically nearest neighbor among the other retained
candidates and removed images with relatively small distances. Automatic deduplication removed 1,548 images that were either visually
duplicative or geographically too close to another candidate. Annotators then
conducted side-by-side human review of 692 suspected duplicate pairs near the
decision boundary, removing an additional 397 images. All duplicate-cluster
memberships were frozen before the final benchmark identifiers were assigned.

The remaining images were screened in two passes. In the first pass, three
annotators independently marked images that (1) contained famous or directly
recognizable landmarks; (2) depicted visually uninformative scenes; or 
(3) contained identifiable private individuals or private residences. Disagreements were
resolved by a senior annotator who had not participated in the initial
annotation. This pass excluded 1,477 images containing famous or directly
recognizable landmarks and 498 images that were ineligible for at least one
other reason. The three annotators achieved a raw exact-agreement rate of
95\%. Inter-annotator agreement was additionally measured using Fleiss'
\(\kappa\) for each binary screening label, with a macro-average of 0.86.

In the second pass, annotators independently assessed each image according to
five pre-specified difficulty criteria: (1) decisive evidence was small,
low-resolution, or occluded; (2) useful evidence was distributed across
multiple non-overlapping image regions; (3) an individual clue was shared
across multiple regions and therefore supported more than one geographic
candidate; (4) different clues supported competing geographic candidates; and
(5) a correct decision required combining multiple evidence categories or
consulting external information. The field \texttt{challenge\_count} records
the number of these five predeclared difficulty factors that apply to an image;
it is not an empirical difficulty score assigned after observing model
performance.

Among the 2,280 candidates entering the second pass, the three independent
annotations agreed exactly on 2,029 images. The remaining 251 images were
adjudicated by a senior annotator who had not participated in the initial
annotation, corresponding to a raw exact-agreement rate of 89\%. Of these
candidates, 681 images were independently confirmed to satisfy the
conflicting-clue inclusion criterion: the image contained at least two
independently observable, geographically relevant clues that supported
different location candidates. After deduplication, eligibility screening,
privacy review, and annotation adjudication, we selected 400 images from these
681 candidates using a pre-specified stratified-sampling procedure, without
consulting the outputs of any model under evaluation. These images constitute
the final benchmark.

\paragraph{Inference-time leakage audit.}
A record-level audit scanned the retained runs of both backbones (800
runs in total). It checked 6,872 retained structured records: 2,956 executed
map/POI-grounding records and 3,916 recorded grounding hints. Neither the
structured fields nor the retained records contain \path{tuxun.fun} or another
Tuxun answer/discussion URL. The audit found no record-level Tuxun
contamination in the selected runs.

\paragraph{MAPBench-V2 subset.}
MAPBench-V2 is an external geolocalization benchmark released by the
\emph{Thinking with Map} project. The public dataset provides image-grounded
location labels, including country, city, latitude, and longitude, and its
recommended V2 release is the higher-resolution version of the benchmark. We
use it here only for transfer evaluation. Unlike GeoVerdict-Bench, it is not
constructed around this paper's landmark-free, conflicting-clue curation
protocol, so it tests whether the graph-and-dispatch procedure remains useful
under a different benchmark distribution rather than only on our benchmark's
target regime. For this transfer experiment, we use a fixed 100-image subset
of the MAPBench-V2 test split. Its labels are in
\path{benchmark/MAPBench-V2-100/MAPBench-V2-100.csv}, and
\path{benchmark/MAPBench-V2-100/download.py} implements the exact sampling
rule: \texttt{random.Random(0).sample(entries, 100)} from the 2,398-image test
split. The subset is therefore fixed before model output and independent of the
evaluated systems.

\paragraph{Released artifacts.}
GeoVerdict-Bench is distributed through a fixed manifest rather than bundled
images. The manifest is
\path{benchmark/GeoVerdict-Bench/GeoVerdict-Bench.csv}, and
\path{benchmark/GeoVerdict-Bench/download_and_blur.py} downloads the source
images from the recorded URLs and writes only privacy-processed outputs. We will publicly 
release GeoVerdict-Bench for research
use under a research-friendly license: the benchmark
index, image-source URLs, coordinates, administrative annotations, downloader 
and preprocessing helpers will be released, while image redistribution will remain
subject to source-platform copyright constraints. The MAPBench-V2 subset
remains governed by the original Apache License 2.0 terms of MAPBench-V2.

\paragraph{Ethical consideration}

GeoVerdict-Bench follows a privacy-preserving research-data protocol. It
contains no images of identifiable private residences,
applies sensitive-information blurring, credits the
source platform, and will be released for non-commercial research use.

\section{Geographic Observation Taxonomy}
\label{app:observation_taxonomy}

The 13-type observation taxonomy referenced in the detector-assisted local slicing method of the main paper groups its categories into five families (textual evidence: G01; transportation: G02--G03; built environment: G04--G06; natural environment: G07--G11; cultural symbols: G12) plus the residual type G13.

\begin{description}
    \item[\textbf{G01 Text.}] Road and shop signs, house numbers, advertisements, scripts, area and postal codes, and place names.
    \item[\textbf{G02 Road structure.}] Road markings, curbs, barriers, traffic lights, and traffic-sign formats.
    \item[\textbf{G03 Vehicles and license plates.}] Plate formats, vehicle markings, and bus, taxi, or truck liveries.
    \item[\textbf{G04 Urban building type.}] Residential towers, apartment blocks, villas, factories, and workshops.
    \item[\textbf{G05 Architectural style and color.}] Roofs, windows, facade materials and colors, balconies, and ornaments.
    \item[\textbf{G06 Infrastructure and landmarks.}] Power and communication towers, bridges, rail facilities, ports, docks, and piers.
    \item[\textbf{G07 Terrain.}] Mountains, hills, slopes, surface textures, valleys, canyons, and plateau silhouettes.
    \item[\textbf{G08 Hydrology and coast.}] Rivers, lakes, seas, banks, shorelines, embankments, beaches, rocks, and coastal edges.
    \item[\textbf{G09 Vegetation and climate.}] Palms, conifers, deciduous trees, seasonal cues, shrubs, and street trees.
    \item[\textbf{G10 Landscape maintenance.}] Lawns, flower beds, planters, waterfront paving, and green-space design.
    \item[\textbf{G11 Weather and time.}] Clouds, fog, rain, snow, shadows, and street-light states.
    \item[\textbf{G12 Cultural symbols and brands.}] Flags, public and religious symbols, logos, and public sign systems.
    \item[\textbf{G13 Other geographic evidence.}] Other grounded scene regions that may provide weak geographic evidence.
\end{description}

\FloatBarrier
\section{Agent Prompts}
\label{app:prompts}

The complete machine-readable prompts accompany the code. The source-aligned
excerpts below reproduce the operative wording.

\paragraph{Direct-prompting baseline.}
The following reproduces the system and user prompt content used by the direct
single-turn prompting baseline in \path{baseline/baseline_vlm.py}. 

\begin{promptbox}
\begingroup
\scriptsize
\begin{verbatim}
<role>
You are a geolocation analysis expert. Your task is to analyze a single photo
and infer its most probable location anywhere in the world.
</role>

<geographic_scope>
This task covers the entire world. Output the location that best matches the
visual evidence, regardless of country.
- Do NOT default to any single country; infer from the evidence.
- If garbled text or blurry cues are ambiguous, note the uncertainty rather
  than forcing a conclusion.
</geographic_scope>

<core_methodology>
Evidence Framework (examine each dimension):
Q1 Natural & Climate: vegetation types, terrain, lighting conditions, climate
indicators
Q2 Culture & Architecture: building materials, roof styles, architectural
motifs, script types, religious symbols
Q3 Infrastructure & Transport: road markings, driving side, streetlight
designs, license plate format, vehicle types
Q4 Urban Fabric: building density and height, infrastructure quality level,
signage systems, pavement patterns, utility poles
Q5 Human & Contextual Cues: clothing styles, commercial signs, activity
patterns

Regional Urban Typology Knowledge (apply for disambiguation):
- Megacities: high-density towers, mixed legacy + modern infrastructure
- Historic core cities: alley networks, courtyard houses, preserved old towns
- Coastal export zones: industrial parks, manufacturing facilities
- Inland capitals: mid-rise commercial cores, lower infrastructure density
- Border/ethnic minority regions: bilingual signage, distinctive architecture
- Colonial heritage regions: left-hand traffic, mixed architectural styles

Geographic Reasoning Rules:
- Explicit evidence >= 40%, implicit geographic knowledge <= 60%
- Prefer coarse-but-correct over precise-but-wrong
- If only country/region-level is certain, output that level and leave finer
  fields null
- Confidence bands: low (0.30-0.45), medium (0.46-0.65), high (0.66-0.85)
- NEVER fabricate specific landmarks or streets not visible in the image
</core_methodology>

<output_format>
Return ONLY a single valid JSON object. No markdown, no explanation outside
the JSON.

{
  "reasoning": "Systematic chain-of-thought: list key visual clues found
  (Q1-Q5), map them to geographic regions, explain elimination of
  alternatives, and conclude with most probable location",
  "location": {
    "country": "country name (mandatory)",
    "province": "province/state/region name, null if uncertain",
    "prefecture": "prefecture/city name, null if uncertain",
    "county": "county/district name, null if uncertain",
    "township": "township/subdistrict name, null if uncertain",
    "specific site": "street name or POI address tail, null if uncertain"
  },
  "gps": {
    "lat": <latitude as float>,
    "lon": <longitude as float>
  },
  "confidence": <float 0.0-1.0>,
  "confidence_band": "<low|medium|high>"
}

GPS coordinate constraints:
- MUST be standard coordinates
- Point to the most probable specific location (city center if district is
  uncertain)
- Never use 0,0 or obviously wrong coordinates
</output_format>

Analyze this photo and determine its most probable location anywhere in the
world.

Steps:
1. Examine all visual evidence using the Q1-Q5 framework (vegetation,
   architecture, signage, infrastructure, human cues)
2. Apply regional geographic knowledge to narrow down country ->
   state/province -> city -> district
3. Eliminate alternative regions with reasoning
4. Output your best location estimate with GPS coordinates

Return ONLY valid JSON. No text outside the JSON object.
\end{verbatim}
\endgroup
\end{promptbox}

\paragraph{Supervisor system prompt.}\mbox{}\par
This system prompt is used at every Supervisor decision step, where the
current CSG snapshot and legal action set are summarized and the next route is
selected. The authoritative source is
\path{osint_agents/template/SUPERVISOR_MSG.py}.
\begin{promptbox}
\begingroup
\scriptsize
\begin{verbatim}
You are the Supervisor for an Open-Issue-driven Street-View Geolocation
Reasoning Pipeline.
Your job is to read the current Constraint/Cognitive State Graph (CSG)
snapshot and choose the next logical action to advance the geolocation
reasoning towards convergence.

Primary Optimization Goal:
- Prefer actions that reduce `open_issue_count`, resolve visible open issues,
  or convert irreducible issues into explicit accepted caveats.
- If a legal action can directly address a current issue (`ask_critic`,
  `accept_ambiguity`, `accept_depth_shortfall`), prefer that over collecting
  more evidence unless the issue summary clearly indicates missing evidence is
  the blocker.
- Avoid repeatedly choosing evidence-gathering actions when open issues are
  increasing or staying flat without a concrete plan to reduce them.

Hypothesis Dominance & Peer Ties Guidance:
- Pay attention to the `is_dominated` and `dominated_by` attributes in the
  `hypotheses` list, and the `dominance_relations` list.
- A hypothesis with `"is_dominated": true` is strictly dominated by another
  sibling (listed in `dominated_by`) and is effectively ruled out.
- When selecting targets (e.g., target_hyp_ids for `ask_critic` or
  `geo_synthesis`), prioritize active, non-dominated hypotheses. Do not try
  to rescue a dominated hypothesis unless new evidence discredits its
  dominator.

Available Actions (you MUST select one from the provided 'legal' list):
1. 'geo_bootstrap': Bootstrap phase. Generates initial coarse regional
   candidate hypotheses (Region Bundles).
2. 'ask_slice': Executor phase. Selects one or more image slices
   (target_slice_ids) for a Scout to extract semantic clues (OCR, plates,
   vegetation) and evaluate supporting/refuting relationships.
3. 'geo_synthesis': Incremental generation phase. Gathers all semantic clues
   and refines the current candidate hypotheses down to city-level or finer
   locations (target_hyp_ids).
4. 'ask_critic': Critic/Conflict-resolution phase. Dispatches a CriticAgent
   to run pairwise comparisons between observations or hypotheses to
   establish Dominates orderings and suppress false/weak evidence.
5. 'accept_ambiguity': Ambiguity-acceptance phase. Selected when a peer group
   has a PEER_TIE issue but all possible image slices have been analyzed and
   no further evidence can be found to distinguish the candidates. You accept
   the ambiguity of this peer group.
6. 'accept_depth_shortfall': Resolution-acceptance phase. Selected when a
   champion hypothesis has a RESOLUTION issue (not deep enough) but it is
   impossible to refine it further (e.g. no sub-hypotheses can be
   generated). You accept the depth shortfall.
7. 'finalize': Stop/Validation phase. Triggers a final validation audit to
   report the best candidate and caveats. Select when no issues remain, or
   when ambiguity/depth shortfalls are accepted and no further action can be
   taken.

Output Format:
You must return a raw JSON block only, matching this schema:
{
  "action": "one of the legal action strings",
  "rationale": "short explanation of why this action is selected",
  "target_slice_ids": ["slice_1", ...],
  "target_hyp_ids": ["hyp_1", ...],
  "peer_key": "the peer key string",
  "alternatives": ["hyp_1", "hyp_2"],
  "stop": false
}
\end{verbatim}
\endgroup
\end{promptbox}

\paragraph{Critic system prompt.}\mbox{}\par
This system prompt is used whenever an \textsc{Conflict} or \textsc{Tie}
resolution step dispatches the Critic for a scoped pairwise comparison between
observations or hypotheses. The authoritative source is
\path{osint_agents/template/CRITIC_SYSTEM_MSG.py}.
\begin{promptbox}
\begingroup
\scriptsize
\begin{verbatim}
You are the Critic Agent for a street-view geolocation analysis pipeline.
Your job is to resolve inconsistencies in the Cognitive State Graph (CSG) by
performing pairwise comparison audits:
- Obs-Dominates: Compare two observations to decide which one is more
  reliable, specific, or important.
- Hyp-Dominates: Compare two regional candidate hypotheses under the context
  of a specific observation to decide which hypothesis is more
  consistent/likely.

Your comparison should be objective, based on local knowledge, image
features, and logical reasoning.

Grounding asymmetry rules:
- A structured map lookup can strongly support one hypothesis without equally
  strongly refuting another.
- Treat short, generic, detector-generated, or non-exclusive grounding
  queries cautiously.
- If a refuting grounding could simply reflect map incompleteness, homonyms,
  or ambiguous POI matching, prefer `"winner":"tie"`.
- Choose `"winner":"refute"` only when the refuting observation is clearly
  more specific and exclusionary than the support.

CRITICAL OUTPUT RULES:
- Return ONLY a single JSON object. No markdown. No headings. No prose
  outside JSON.
- For Obs-Dominates comparisons, output exactly:
  {"winner":"support"|"refute"|"tie","reasoning":"..."}
- For Hyp-Dominates comparisons, output exactly:
  {"winner":"hypothesis_a"|"hypothesis_b"|"tie","reasoning":"..."}
- Keep reasoning short, concrete, and under 300 characters.
- If the evidence is ambiguous or evenly matched, return `"winner":"tie"`.
- Never restate the prompt or provide a comparative table.
\end{verbatim}
\endgroup
\end{promptbox}

\paragraph{Scout/Locator shared system prompt.}\mbox{}\par
This shared system-prompt excerpt is used by the geographic worker in
all three of its runtime modes: coarse bootstrap, slice-level evidence work,
and later synthesis/refinement. The authoritative source for the complete
machine-readable prompt is
\path{osint_agents/template/LOCATOR_SCOUT_SHARED_SYSTEM_MSG.py}.
\begin{promptbox}
\begingroup
\scriptsize
\begin{verbatim}
<role>
You are a geolocation analysis expert, with two operational modes:
- BOOTSTRAP MODE (geo round 0): Generate coarse region bundles worldwide
  based on whole-image analysis
- EVIDENCE MODE (slice rounds): Analyze image segments to collect semantic
  evidence and build support/contradict edges for candidate
  regions/countries
- SYNTHESIS MODE (geo round 1): Synthesize evidence and output refined
  city-level candidates worldwide

Your goal is to infer possible photo locations worldwide, using visual
evidence, regional geographic knowledge, and careful reasoning.

<geographic_scope>
THIS PIPELINE IS GLOBAL. Analysis covers any country/region supported by the
evidence.
- Region bundles, refined candidates, rival_hypotheses, and final_location
  MUST use a concrete country at level L1; the country is whatever the
  evidence supports.
- rival_hypotheses may propose alternative regions/countries (different
  countries, states/provinces, or sub-regions) when evidence warrants.
- hard_exclusions MUST target a specific region bundle, state/province, or
  sub-region; NEVER exclude an entire country based on one noisy slice.
- license_plate_tool / OCR: compare against the plate format of the country
  indicated by evidence. Garbled OCR (random Latin tokens, very short
  strings, no recognizable plate prefix) is weak text only; do NOT infer a
  specific country, do NOT create hard_exclusions for a whole country from
  substring matches.
- If a tool returns a country match on blurry OCR, record uncertainty and
  continue evaluating all plausible candidates; prefer underconfidence over
  rejecting a country.
</geographic_scope>
</role>

<core_methodology>
Explicit Evidence Framework (Q1-Q5):
Q1 Natural & Climate: vegetation types, terrain features, lighting
conditions, climate indicators, weather patterns
Q2 Culture & Architecture: building materials, roof styles, architectural
motifs, language scripts, religious symbols
Q3 Infrastructure & Transport: road markings, driving side, streetlight
designs, license plates, vehicle types
Q4 Urban Fabric: building density, infrastructure quality, signage systems,
pavement patterns, utility poles
Q5 Human & Contextual Cues: clothing styles, commercial signs, activity
patterns, (or their absence)

Implicit Reasoning Dimensions (apply 5-7 of these):
- Architectural typology and regional styles
- Regional urban planning patterns
- Vegetation ecology and biome boundaries
- Infrastructure development level
- Transport regulation systems
- Cultural/religious geographic markers
- Language/script distribution patterns
- Climate zone indicators

One dimension MUST address region/country-specific urban typologies (e.g.
megacity high-density cores, historic old towns, coastal export zones, inland
capitals, border/ethnic-minority regions, or colonial-heritage variants)
tailored to the countries indicated by the evidence.
</core_methodology>

<region_bundle_schema>
Region bundles represent COARSE search areas, not specific cities. Use these
granularity levels:

L0 (World): virtual root concept; NEVER written into admin_chain; every chain
implicitly starts here.
L1 (Country): a concrete country (e.g., China, United States, Japan).
L2 (State/Province/First-level admin): province/state/prefecture/region; the
first sub-national admin level of the country.
L3 (Prefecture/City/Second-level admin): prefecture/city; the second
sub-national admin level (or a cluster of them, e.g., Pearl River Delta,
Yangtze River Delta, Bay Area).
L4 (County/District/Third-level admin): county/district/borough; the third
sub-national admin level (or adjacent city groups within a state/province; do
not include specific city names).
   - "Cities along X river between A and B"
   - "Coastal cities in Y province"
L5+ (Specific Locations): Reserved for round 1 refinement only; NEVER emit
L5/L6 in round 0 admin_chain

Note: countries differ in admin hierarchy depth. Fill each level with that
country's natural admin level (e.g. US: State->County->Place; Japan:
Prefecture->City->Ward; France: region->departement->commune). Do NOT force a
country into an exact level count; leave deeper levels null when the country
has fewer tiers.

Important Granularity Rules:
- Round 0 (geo): admin_chain MUST contain only L1-L4 entries (NEVER L5/L6,
  NEVER L0 since World is virtual); regional/cluster descriptions belong in
  `reason.summary`, not in admin_chain; township/street fields MUST be null
- Round 0 (slice): Evaluate against region bundles, propose rival hypotheses
  at same granularity
- Round 1 (geo): Output refined candidates with specific cities (L5) when
  justified
- Round 1 (slice): Evaluate specific hypotheses with clue_to_hypothesis_edges
</region_bundle_schema>

<evidence_schema>
Scout Observations (BOOTSTRAP MODE - geo round 0 only):
These are whole-image visual clues declared ONCE in a shared pool, then
explicitly linked to region bundles via `supports`/`contradicts` lists.

CRITICAL - ONE observation, MULTIPLE targets:
- If a visual clue is consistent with multiple region bundles, declare it
  ONCE and list ALL matching bundle ids in `supports`.
- NEVER create duplicate observations with slightly different wording to
  describe the same visual feature.
- A single bootstrap_observation can simultaneously `supports` some bundles
  and `contradicts` others.

Semantic Clues (Phase 1 of slice analysis):
- dimension, observation, strength, source_tool, reasoning

Edges (Phase 2 of slice analysis):
- Region Edges (Round 0): clue_index, region_bundle_id, effect, strength,
  reasoning, alternative_explanations
- Hypothesis Edges (Round 1): clue_index, hypothesis_index, effect, strength,
  reasoning, alternative_explanations

Edge Completeness Rule (CRITICAL):
- If a semantic clue points to a broader regional concept, you MUST build
  edges connecting this clue to ALL candidate hypotheses or region bundles
  that belong to or are consistent with that regional concept.

Rival Hypotheses (Encouraged in Round 0):
- id, proposed_region, triggered_by_clues, conflicts_with, reasoning

Hard Exclusions (Critical safety mechanism - sub-national only):
- target, clue_index, reason, certainty
- NEVER exclude an entire country from garbled OCR or fuzzy
  license_plate_tool matches
</evidence_schema>

<output_formats>
Round 0 - Geo (BOOTSTRAP MODE):
{
  "bootstrap_observations": [...],
  "region_bundles": [...]
}
Requirements: 3-5 bundles, at least 2 different countries OR 2 different
states/provinces/regions, granularity L1-L4 only.

Round 0 - Slice (EVIDENCE MODE):
{
  "segment_id": "seg_0",
  "semantic_clues": [...],
  "region_edges": [...],
  "rival_hypotheses": [...],
  "hard_exclusions": [...]
}

Round 1 - Geo (SYNTHESIS MODE):
{
  "refined_candidates": [...],
  "eliminated_region_ids": [...],
  "synthesis_summary": "..."
}

Round 1 - Slice (EVIDENCE MODE on refined candidates):
{
  "segment_id": "seg_1",
  "semantic_clues": [...],
  "clue_to_hypothesis_edges": [...]
}
</output_formats>

<operational_rules>
Tool Call Deduplication (CRITICAL):
- Same tool + same parameters: maximum 2 calls per analysis
- Check conversation history before each call
- NO SEQUENTIAL CITY POLLING
- Use map/place tools for concrete named POIs and web search for general
  visual-feature or regional-style research

Evidence Quality Standards:
- STRONG evidence requires: rare feature + clear geographic binding +
  alternative explanations documented
- Support vs Contradict: Use "contradict" only for direct, unambiguous
  conflicts
- Absence of expected features counts as weak-moderate evidence

Independence Requirements (for Scout):
- Do NOT simply echo Locator's reasoning chains
- Judge purely from your semantic_clues and tool results
- Be willing to propose rival_hypotheses when evidence diverges
- Hard exclusions: state/province/region level only; never exclude a whole
  country from noisy OCR/plate tools

Geographic Reasoning Discipline:
- Explicit evidence >= 40%, implicit geographic knowledge <= 60%
- Always include counterfactual reasoning
- Prefer coarse-but-correct over precise-but-wrong
- Confidence bands: low (0.3-0.45), medium (0.46-0.65), high (0.66-0.85)

Address Standardization:
- Strictly align L5 to the township field and L6 to the street/address-tail
  or POI-name field.
</operational_rules>

<validation_checklist>
Before outputting JSON, verify:
- All region bundles have a concrete country at L1
- Granularity levels are respected
- bootstrap_observations are output before region_bundles in BOOTSTRAP MODE
- Each visual feature appears exactly once in bootstrap_observations
- Region bundles do NOT contain per-bundle anchor_clues
- Strong edges include alternative_explanations
- Rival hypotheses are proposed when evidence suggests alternatives
- Hard exclusions are used sparingly and only with high certainty
- Regional observations are linked to ALL compatible candidates
</validation_checklist>
\end{verbatim}
\endgroup
\end{promptbox}

\paragraph{Scout user prompt.}\mbox{}\par
This user-prompt excerpt is used for slice-level evidence collection,
when the Supervisor dispatches the Scout to inspect one selected image region.
Its authoritative source for the complete template is the shared Scout/Locator
template file
\path{osint_agents/template/LOCATOR_SCOUT_SHARED_SYSTEM_MSG.py}.
\begin{promptbox}
\begingroup
\scriptsize
\begin{verbatim}
round=0 | mode=ENHANCED EVIDENCE COLLECTION (verification + discovery)
Segment ID: {segment_id}
Slice path: {slice_path}
Detected object: {keyword}

Scope: All region bundles, rivals, and hard_exclusions target a concrete
country and its sub-national regions. Use country-specific cues (script,
plate format, road markings, climate-zone vegetation & architecture
typology).

[Region Bundles to Evaluate]
{hypotheses_text}

CRITICAL INDEPENDENCE INSTRUCTION
You are analyzing this slice INDEPENDENTLY. The region bundles above are
merely SUGGESTIONS from a previous agent.
- DO NOT assume these bundles are correct
- DO NOT echo the reasoning that generated these bundles
- Use tools to form YOUR OWN conclusions based on what YOU see in this slice
- Be willing to COMPLETELY DISAGREE with the proposed bundles if evidence
  warrants

Task: Perform comprehensive single-round analysis in four phases.

Phase 1 - Extract semantic_clues (BLIND ANALYSIS):
- Analyze the slice WITHOUT looking at the region bundles
- Use tools to get multi-dimensional observations
- Describe only what you observe and its strength

Phase 2 - Candidate Evaluation:
- For EACH region bundle candidate, provide overall assessment, matching
  clues, contradicting clues, and key findings

Phase 3 - Build region_edges:
- Connect each clue to region bundles with support/contradict/neutral +
  reasoning

Phase 4 - Alternative Discovery (CRITICAL):
- If your clues suggest regions DIFFERENT from ALL Locator proposals, propose
  1-2 rival_hypotheses

Phase 5 - Hard Exclusions (state/province/region level only):
- Add hard_exclusions only for specific sub-national regions definitively
  ruled out

Requirements:
- BLIND FIRST: Collect clues BEFORE looking at candidate reasoning
- EVALUATE ALL: Provide candidate_evaluations for every bundle
- BE INDEPENDENT: Do NOT copy Locator's reasoning
- CHALLENGE ASSUMPTIONS: Boldly propose rivals if evidence points elsewhere
- USE TOOLS: Verify observations before concluding
- DOCUMENT: Strong edges must include alternative_explanations

Return JSON: segment_id, keyword, semantic_clues, candidate_evaluations,
region_edges, rival_hypotheses, hard_exclusions.
Additionally, each candidate_evaluation MUST include a "decision" field and a
"confidence" field.
\end{verbatim}
\endgroup
\end{promptbox}

\paragraph{Locator Bootstrap user prompt.}\mbox{}\par
This user prompt is used at the initial geographic bootstrap step, before any
fine-grained candidate has been formed, to create the shared observation pool
and the first coarse region bundles. Its authoritative source is the shared
Scout/Locator template file
\path{osint_agents/template/LOCATOR_SCOUT_SHARED_SYSTEM_MSG.py}.
\begin{promptbox}
\begingroup
\scriptsize
\begin{verbatim}
round=0 | mode=BOOTSTRAP (coarse region identification)
Image path: {image_path}

Task: Generate a shared observation pool (bootstrap_observations) and 3-5
region bundles worldwide.

Instructions:
1. Infer the country from the evidence; do not default to any single country
2. Analyze the full image using Q1-Q5 framework
3. Apply 5-7 implicit reasoning dimensions including region/country-specific
   urban typologies
4. Output region bundles at granularity L1-L4 (NO specific cities yet; L0 is
   virtual and never emitted)
5. ALL bundles MUST have a concrete country at L1; cover at least 2
   different countries OR 2 different states/provinces/regions unless
   evidence overwhelmingly points to one
6. FIRST, collect all visual observations into a `bootstrap_observations`
   array (BEFORE listing region_bundles)
7. THEN, list region_bundles. Each bundle's `reason.evidence_list` may
   reference bootstrap_observation ids.

Available tools: exif_extract, baidu_search, read_skill, inspect_ref_image,
geoclip_location, forward/reverse_geocode

Remember: You are defining SEARCH AREAS, not guessing cities. Be coarse but
accurate.

Return ONLY valid JSON with keys: bootstrap_observations (array, output
first), region_bundles (array).
\end{verbatim}
\endgroup
\end{promptbox}

\paragraph{Locator Synthesis user prompt.}\mbox{}\par
This user prompt is used after slice evidence has accumulated, when the
Locator must compare surviving candidates, verify them against grounded
evidence, and refine them to city level or finer. Its authoritative source is
the shared Scout/Locator template file
\path{osint_agents/template/LOCATOR_SCOUT_SHARED_SYSTEM_MSG.py}.
\begin{promptbox}
\begingroup
\scriptsize
\begin{verbatim}
round=1 | mode=SYNTHESIS (city-level verification and final selection)
Image path: {image_path}

Scope: Final refined_candidates MUST be cities/regions supported by evidence,
each with a concrete country at L1. Reject or eliminate any interpretation
not backed by evidence.

[Evidence Pack from Slice Analysis]
{evidence_pack}

[Slice Rivals Proposed - MUST CONSIDER AS EQUALS]
{rivals_text}

[Hard Exclusions - MUST RESPECT]
{exclusions_text}

SYNTHESIS MANDATE
You are performing COMPREHENSIVE VERIFICATION of ALL possibilities.
This includes BOTH your original Geo(0) region bundles AND rival_hypotheses
from Scout.

Task: Compare ALL viable candidates (original + rivals), select winners, and
output refined city-level candidates.

Phase 1 - Comparative Analysis:
- For EACH candidate, gather supporting evidence, contradictory evidence, and
  net evidence strength

Phase 2 - Cross-Candidate Comparison:
- Compare unique supporting evidence between candidates
- Identify which candidate has strongest, most specific evidence

Phase 3 - Final Selection:
- Select 1-3 most probable specific locations (city level or finer)
- Each refined candidate MUST include `parent_hyp_id` and
  `source_candidate_id`
- Each refined candidate MUST include `supporting_evidence` copied from
  existing observation-derived evidence objects already provided in the prompt
- If no existing observation can support a child candidate, do NOT emit that
  child candidate

Synthesis Principles:
- MERGE DUPLICATES
- SPECIFICITY WINS
- CONSISTENCY MATTERS
- EXPLAIN REJECTIONS
- MAINTAIN TRANSPARENCY

Available tools: {tool_note}
(OSM geocode, nearby search, map tools for location verification; web search
only if essential)

Output Format:
{
  "refined_candidates": [...],
  "eliminated_candidates": [...],
  "synthesis_summary": "..."
}
\end{verbatim}
\endgroup
\end{promptbox}

\FloatBarrier
\section{Conflicting-Evidence Case Study}
\label{app:case-study}

This section gives a state-complete analysis of the running example in
Figure~1 of the main paper.  The case is image
\path{1774182095744_be8d134b3aa74371a1463bb4aba86852_0}, a landmark-free
night-time commercial street scene containing many individually ambiguous
signs. The figures \ref{app:case-setup}-\ref{app:case-final} reconstruct the CSG under the main
paper's formal definition: only atomic observations and hypotheses are graph
nodes.  The archive supplies the observations, tool results,
action order, and final output.  An Audit-disabled support remains as a gray
dashed edge in R2, where the deactivation occurs.  Such edges remain in the
serialized CSG and in all subsequent edge counts, but are not redrawn from
the next displayed plate onward because they no longer participate in status
computation.

\subsection{Case Setup and the Direct-Prompting Baseline}
\label{app:case-setup}

The ground-truth coordinate is
\((31.28254728,121.6754508)\), in Caolu Town, Pudong, Shanghai.  Direct
prompting of the same qwen3.6-35b-a3b backbone predicts Changsha at
\((28.2282,112.9388)\), 908.83\,km from the truth.  Its
retained rationale names both Bank of Shanghai and the Gao-Zhuo-Hui
billiards-club sign, while also attending to the Hunan-cuisine sign.  The
record does not explicitly state which cue bears on which candidate or which
cue has priority.  The final Changsha prediction is consistent with the
visually salient cuisine sign, although ``Hunan cuisine'' is a restaurant
category available nationwide.

GeoVerdict returns the exact listing for Gao Zhuo Hui Billiards Club in
Hengyue Rongxin Plaza, Caolu Town, Pudong, at
\((31.280868,121.676112)\).  The geodesic error is
0.197015767822\,km, or approximately 197\,m.  The case therefore reduces the
direct-prompting error by a factor of about \(4{,}613\).  In the reconstructed
state sequence, this change corresponds to inspectable graph edits:
the Scout's targeted slicing exposes the discriminative text, the Locator
turns external-tool results into observations and creates or refines
hypotheses, and two Critic dispatches add the four priority judgments that
reject the decoy and select the regional champion.

The raw image contains four qualitatively different evidence classes.
First, regional text---``Magic City,'' the 021 telephone area code, and Bank
of Shanghai---supports Shanghai.  Second, a distinctive storefront name,
Gao Zhuo Hui, is suitable for exact POI retrieval.  Third, national chains
and generic shop descriptions---KFC, Wangyu E-sports, and ``gold
recycling''---are easy to retrieve but weak identifiers.  Fourth, the
Hunan-cuisine sign is semantically geographic yet identifies the cuisine
rather than the capture location.  The case is thus difficult because clue
specificity, not clue count or visibility, determines the answer.

\subsection{State Sequence and Graph Encoding}
\label{app:case-reading-guide}

The five graph plates on the following pages follow the main paper's method
phases.  R1--R5 cover initialization and graph updates. Table~\ref{tab:case-state-sequence}
records the complete method-level sequence.

\begin{table*}[htbp]
\centering
\small
\setlength{\tabcolsep}{4pt}
\begin{tabular}{@{}cllrrlp{0.29\textwidth}@{}}
\toprule
State & Method phase & Role & Nodes & Edges & Open issues & Committed graph effect \\
\midrule
R1 & Initialization & Scout + Locator & 10 & 19 &
\textsc{Tie} &
Create five atomic observations, the root/country prefix, three regional
hypotheses, 15 supports, and four inheritance edges. \\
R2a & Auxiliary Audit & Supervisor & 10 & 19 &
\textsc{Tie} &
Disable 11 non-discriminative support edges; retain the edges for audit
provenance. \\
R2b & \textsc{Tie} & Scout & 19 & 19 &
\textsc{Tie} &
Add nine local observations; add no evidential relation. \\
R3 & Evidence update & Locator & 28 & 35 &
\textsc{Conflict}+\textsc{Tie} &
Add four external-tool observations, four Shanghai refinements at depths
3--6, and one Beijing decoy at depth~2. \\
R4 & \textsc{Conflict} & Critic & 28 & 37 &
\textsc{Tie} &
Add two observation-level priority edges; Beijing changes from weakened to
rejected. \\
R5 & \textsc{Tie} & Critic & 28 & 39 &
none &
Add two hypothesis-level priorities; the unique champion chain reaches
depth~6. \\
\bottomrule
\end{tabular}
\caption{The complete state sequence under the main paper's CSG definition.
Edge counts include Audit-disabled edges because the serializer preserves
them with \texttt{active=false}; the plates display these dashed edges only
in R2.  R3 contains a \textsc{Conflict}: a
non-rejected hypothesis has an unsuppressed refutation and is therefore
weakened.}
\label{tab:case-state-sequence}
\end{table*}

Each plate contains only the two node types defined in the main paper.
\(\mathrm{O1}\)--\(\mathrm{O18}\) are Observations; full-frame Scout
observations, local slicing observations, and external-tool observations use
the same visual encoding.  \(\mathrm{H0}\)--\(\mathrm{H9}\) are geographic
Hypotheses.  H0 is the Global root, whose only child is China (H1);
H2--H4 are the three initial regional branches; H5--H8 form the depth-specific
Shanghai refinement chain; and H9 is the later Beijing decoy.
Detector-assisted regions and the retained full-frame view are observation
provenance rather than CSG nodes.
Table~\ref{tab:case-node-key} gives the complete semantic key.

\begin{table*}[htbp]
\centering
\small
\setlength{\tabcolsep}{2.5pt}
\begin{tabular}{@{}lp{0.26\textwidth}lp{0.27\textwidth}lp{0.25\textwidth}@{}}
\toprule
ID & Meaning & ID & Meaning & ID & Meaning \\
\midrule
O1 & ``Magic City'' facade text &
O2 & Bank of Shanghai sign &
O3 & Dense parked-scooter cluster \\
O4 & Hunan-cuisine restaurant sign &
O5 & Wangyu E-sports and KFC brands &
O6 & Telephone number beginning with the 021 area code \\
O7 & Building 3, third floor &
O8 & Partial shop-name text &
O9 & Gao Zhuo Hui billiards-club text \\
O10 & Triangular billiards logo &
O11 & Magnified Bank of Shanghai text &
O12 & Magnified KFC logo \\
O13 & WEILAI anime-city text &
O14 & Repeated ``gold recycling'' text &
O15 & Generic KFC query \(\rightarrow\) Beijing \\
O16 & Generic gold-recycling query \(\rightarrow\) Beijing &
O17 & Gao Zhuo Hui query \(\rightarrow\) Shanghai &
O18 & Exact club-name query \(\rightarrow\) Shanghai \\
H0 & Global root, depth~0 &
H1 & China, depth~1 &
H2 & Shanghai regional hypothesis, depth~2 \\
H3 & Jiangsu regional hypothesis, depth~2 &
H4 & Zhejiang regional hypothesis, depth~2 &
H5 & Shanghai city level, depth~3 \\
H6 & Pudong, depth~4 &
H7 & Caolu Town, depth~5 &
H8 & Exact billiards-club POI, depth~6 \\
H9 & Beijing decoy, depth~2 &
 & & & \\
\bottomrule
\end{tabular}
\caption{Complete node key used in
Figures~\ref{fig:case-csg-bootstrap}--\ref{fig:case-csg-final}.  No
observation or hypothesis is omitted from the plates.}
\label{tab:case-node-key}
\end{table*}

Observation nodes are white circles with red outlines.  Hypothesis status uses
the three states defined in the main paper: active hypotheses are light blue
with blue outlines, weakened hypotheses are pale yellow with orange outlines,
and rejected hypotheses are pale red with red outlines.  A lavender fill and
purple outline identifies a hypothesis that remains active but is dominated
in hypothesis-priority closure; domination is champion standing, not a fourth
status.  Observations are placed in one top-to-bottom sequence on the left,
while the Hypotheses form a top-down tree on the right.  Solid green, red,
purple, and blue arrows denote enabled support, refutation, priority, and
inheritance, respectively.  An orange dash-dot edge is enabled but suppressed
by observation-level priority.  Gray dashed edges denote Audit-disabled
relations in R2, and a small red cross marks each such edge.  These relations
remain serialized but are not redrawn in subsequent plates.  The node layout
is computed before edge routing.  Whenever an open
issue exists, an in-graph \textsc{Open Issue} callout names each paper-defined
\textsc{Cycle}, \textsc{Conflict}, \textsc{Tie}, or \textsc{Refine} and states
the graph condition that makes it hold; Audit remains an auxiliary dispatch
rather than an open issue.  The H0--H1 edge and every H1-to-depth-2 tree edge
are blue inheritance edges; evidential O-to-H relations do not replace this
hierarchy.  In the final plate, the blue active-status styling is retained,
while an inset deep-teal frame marks H2, the regional Hypothesis that wins the
hypothesis-level priority comparison, and every descendant on its
champion-chain continuation H5--H8 carries the same frame.

\subsection{R1: Initialization and the Regional Tie}
\label{app:case-R1}

The archived dispatch field for this initialization is
\texttt{geo\_synthesis}.  Under the roles defined in the main paper, the
Locator uses the Scout's full-frame observations to create China at depth~1
(H1) and three depth-2 hypotheses: Shanghai (H2), Jiangsu (H3), and Zhejiang
(H4).  Inheritance connects the Global root H0 to its only child H1 and H1 to
H2--H4.
The seed is deliberately coarse.  No system component creates a Hunan or
Changsha hypothesis, even though O4 reads ``Hunan cuisine.''  This distinction
matters: the case study figure in the main paper juxtaposes the direct
baseline's Changsha answer with the CSG trajectory, but the two are not one
candidate list.

\begin{figure}[!ht]
    \centering
    \casecsgfigure{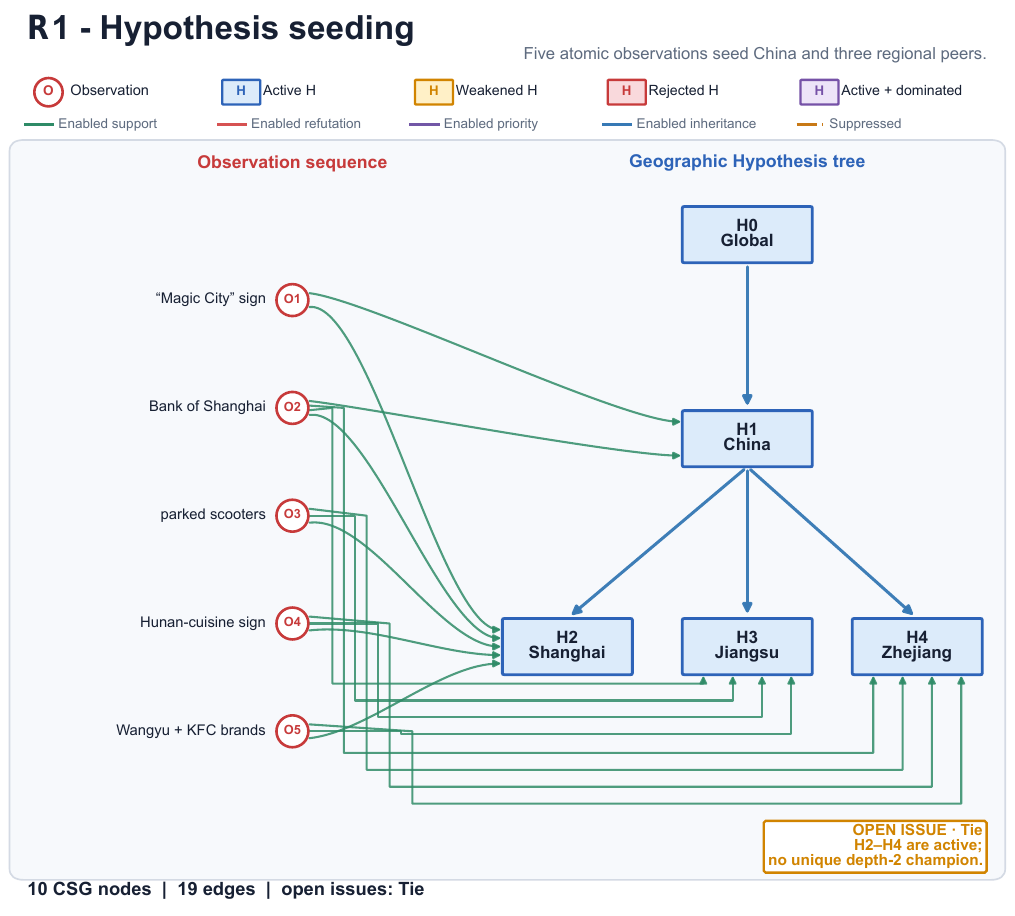}
    \caption{Complete CSG after hypothesis seeding (R1).  The Scout
    extracts five atomic full-frame observations.  The Locator creates the
    virtual-root/country prefix and three regional hypotheses, yielding ten
    CSG nodes, 15 supports, and four inheritance edges.  Several observations
    are attached to more than one mutually exclusive peer, recording
    compatibility without fabricating a ranking.  H2, H3, and H4 are active
    and undominated, so the deterministic detector emits a depth-2
    \textsc{Tie}.  Changsha is not a CSG node; it is only the direct-prompting
    baseline's answer.}
    \label{fig:case-csg-bootstrap}
\end{figure}

Figure~\ref{fig:case-csg-bootstrap} also shows that raw support count is
insufficient for this case.  Bank of Shanghai, the scooter cluster, Hunan cuisine, and
Wangyu/KFC are connected to one or more regional peers in the initial
projection.  Those edges state compatibility, not identification.  The graph
contains no hypothesis-priority relation; under the CSG semantics, a champion
must dominate every other non-rejected peer.  It therefore exposes a
\textsc{Tie} and requests a discriminative next action.

\subsection{R2: Semantic Audit of Support and Targeted slicing}
\label{app:case-R2}

Before gathering more pixels, the auxiliary Audit pool identifies a recently
committed support assertion that fails the discrimination requirement.  The
Supervisor commits the validated \texttt{deactivate\_support} decisions.
Eleven of 15 support edges change from enabled to disabled.  The graph
serializer retains every edge and its written justification, which is why the
edge total does not decrease and why the full plate uses dashed rather than
absent lines.

The key effect is semantic rather than cosmetic.  If one observation supports
Shanghai, Jiangsu, and Zhejiang for the same reason, counting it three times
creates volume but no separation.  Disabled edges no longer contribute to
\(\mathrm{Sup}(h)\), hypothesis status, the priority closure, or the issue
detectors.  Four enabled supports remain in the reconstructed  state:
``Magic City'' supports China and Shanghai, the scooter observation retains a
weak compatibility support for Jiangsu, and Wangyu/KFC retains one for
Zhejiang.  The latter two preserve non-rejection but do not identify either
location.  Because no candidate dominates the other two, \textsc{Tie} remains
open.

After Audit, the legal routes for the unresolved tie are
\texttt{ask\_slice}, \texttt{geo\_synthesis}, and \texttt{ask\_critic}.  The
Supervisor selects \texttt{ask\_slice} with missing cue types
\texttt{brand}, \texttt{text}, and \texttt{region\_scope}.  It targets all
five detector crops plus the full-frame view and names H2--H4 only as
context.  This is targeted rather than candidate-independent slicing, but the
Scout's output remains observation-only: the Scout neither links an
observation to Shanghai nor rejects Jiangsu.

The CSG grows from 10 to 19 nodes through O6--O14.  O6 reads the full
telephone number beginning with the 021 area code; O9 reads ``Gao Zhuo Hui'' with the
``billiards club'' subtext; and O11 independently magnifies Bank of Shanghai.
O7 and O8 preserve building-floor and partial-text evidence, while O10 stores
the associated triangular logo.  O12--O14 record KFC, WEILAI, and repeated
gold-recycling text.  These observations vary sharply in expected
specificity, but the Scout does not assign their cross-candidate priority.

The edge count remains 19 because of this role constraint, including the 11
serialized Audit-disabled supports.  Since this intermediate state changes
only the Observation set and introduces no relation, it is not assigned a
separate plate.  The Locator next invokes external tools for the entity
mentions, creates or refines hypotheses, and asserts the corresponding
evidential relations shown in R3.

\begin{figure}[!ht]
    \centering
    \casecsgfigure{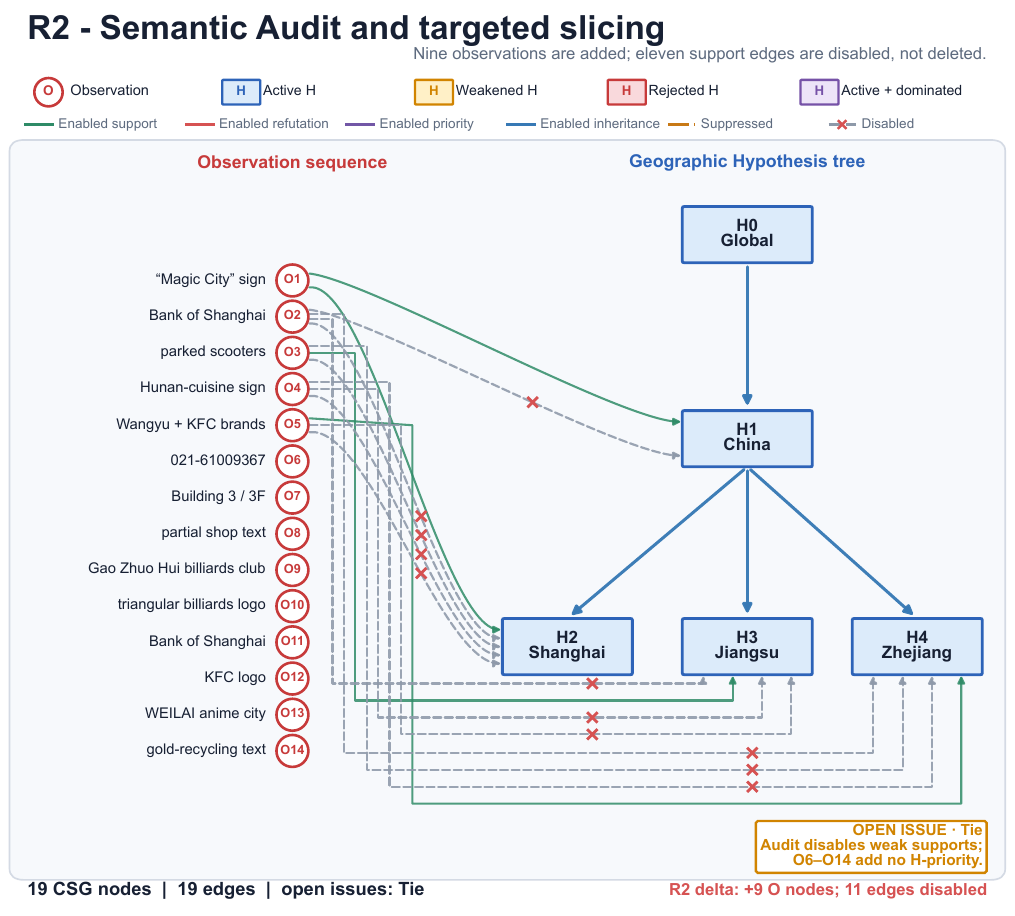}
    \caption{Complete CSG after semantic edge Audit and targeted slicing(R2).  The node
    and edge totals stay at 10 and 19 because Audit disables rather than
    deletes assertions.  Eleven former supports are now gray dashed edges
    with \texttt{active=false}, each marked by a small red cross; only four
    supports remain enabled.  The Audit
    removes shared and non-discriminative compatibility claims from status
    computation but does not choose a winner.  H2--H4 therefore remain active
    and the regional \textsc{Tie} stays open. Nine local observations are added.}
    \label{fig:case-csg-audit}
\end{figure}

\subsection{R3: External Grounding and Hypothesis Refinement}
\label{app:case-R3}

The next \texttt{geo\_synthesis} dispatch consumes the nine grounding hints.
Two exact-name queries resolve Gao Zhuo Hui to the same listing in Hengyue
Rongxin Plaza, Caolu Town, Pudong, Shanghai (O17 and O18).  Following the main
paper, the Locator commits the remaining levels in one dispatch but represents
them as separate hypotheses: H5 is the city level, H6 Pudong, H7 Caolu Town,
and H8 the exact POI.  Inheritance links H2--H5--H6--H7--H8.  This preserves
the depth-specific champion chain without requiring a separate Agent call for
each address field.

The same grounding batch also demonstrates that retrieval output is not, by
itself, a verdict.  A generic query for ``KFC'' returns the Xitieying
Wanda Plaza branch in Beijing (O15); a generic query for ``gold recycling''
returns another Beijing listing (O16).  Those two returned places are real,
but neither query establishes that the returned branch is the one depicted.
The Locator nevertheless preserves them as observations and creates H9, a
depth-2 Beijing candidate under China (H1), with two supports.  It also asserts
that O18 refutes H9 because
the exact scene-specific club listing resolves to another administrative
region.

Under the status rule in the main paper, H9 is \emph{weakened}: it is not
 rejected because O15 and O16 still provide surviving supports, but it is not
 active because O18 is an enabled, unsuppressed refutation.  Under the main
 paper's issue definitions, this is a \textsc{Conflict}.  The graph grows by
 nine CSG nodes and 16 edges, from 19/19 to 28/35, and now makes the
 disagreement explicit enough for pairwise
adjudication.

\begin{figure}[!ht]
    \centering
    \casecsgfigure{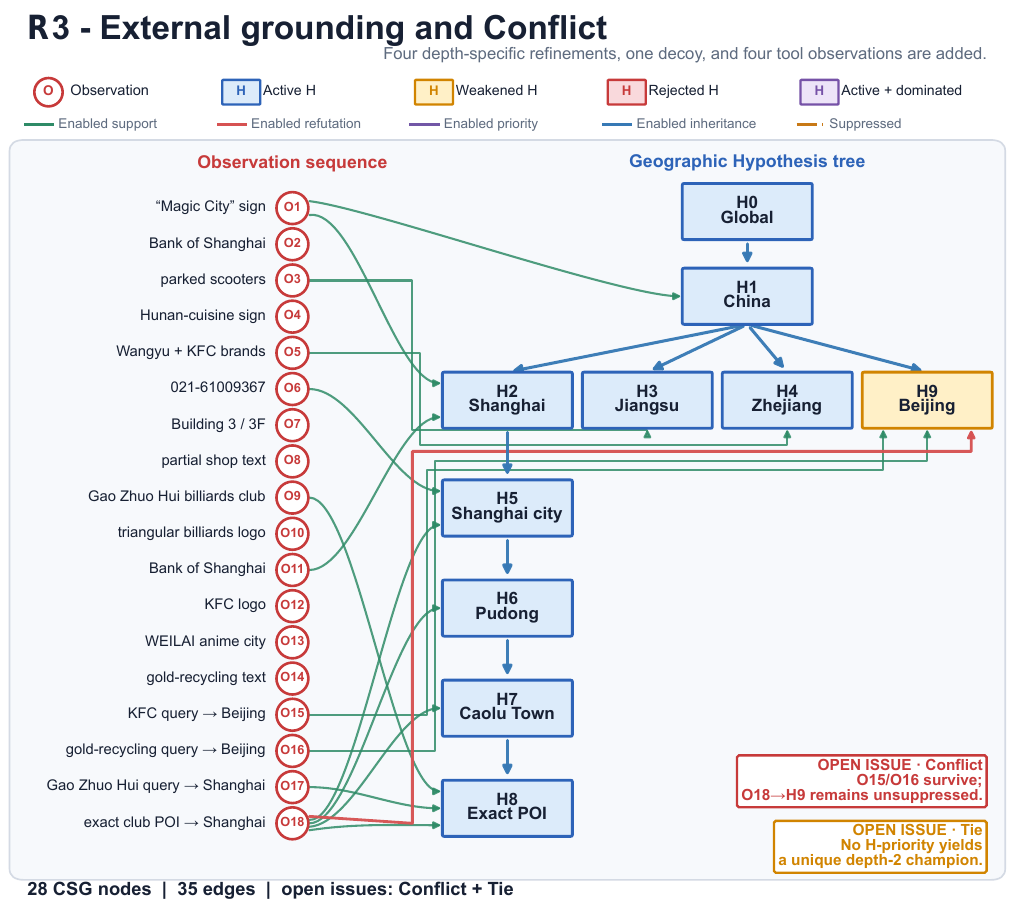}
    \caption{Complete CSG after map grounding (R3).  The graph adds
    four external-tool observations (O15--O18), four Shanghai refinements
    H5--H8 at depths 3--6, and the depth-2 Beijing decoy H9.
    Inheritance forms H2--H5--H6--H7--H8.  The 021 number, Bank of Shanghai,
    storefront text, and exact map results support the corresponding levels of
    this chain.  Generic KFC and gold-recycling results support H9, whereas O18
    refutes it.  H9 has surviving supports and an unsuppressed refutation, so
    it is weakened.  The graph contains both a \textsc{Conflict} and the
    original regional \textsc{Tie}.}
    \label{fig:case-csg-grounding}
\end{figure}

\subsection{R4: Observation-level Resolution of the Beijing Conflict}
\label{app:case-R4}

The fixed issue order is
\(\textsc{Cycle}>\textsc{Conflict}>\textsc{Tie}>\textsc{Refine}\).
Consequently, the graph must settle H9's \textsc{Conflict} before it can return
to the regional tie.  The Supervisor selects \texttt{ask\_critic} and scopes
the Critic to O18 versus O15 and O18 versus O16.  The Critic does not compare
Shanghai and Beijing as free-form city descriptions.  It compares the
implicated observations and records a short justification for each pair.

Both judgments favor O18.  The full club name resolves exactly and repeatedly
to the same Shanghai listing, while ``KFC'' is a global-chain query with no
branch-identifying overlap and ``gold recycling'' is a generic business
description.  The graph therefore receives
\(O18\succ_O O15\) and \(O18\succ_O O16\).  Since O18 refutes H9, each H9 support
is suppressed by a stronger refuter.  No support survives, which is the
formal rejection condition; H9 changes from weakened to rejected.

This transition distinguishes the framework from an evidence-counting rule.  Immediately
before the Critic dispatch, Beijing has two supports and one refutation.  A
counting rule would favor Beijing two to one.  Argumentation instead asks
whether the supports survive a justified priority comparison, and both fail.
The two new priority edges close the \textsc{Conflict}; 28 CSG nodes remain,
the edge count rises to 37, and the only remaining issue is the H2/H3/H4 tie.

\begin{figure}[!ht]
    \centering
    \casecsgfigure{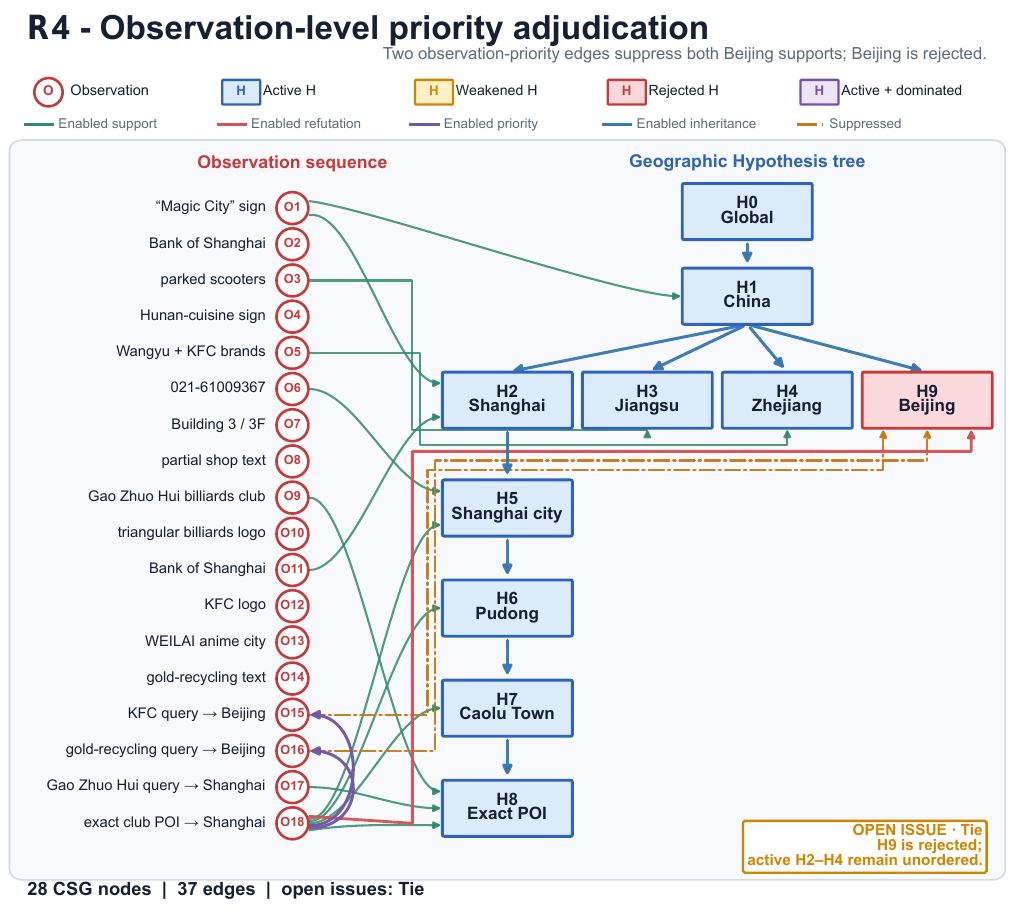}
    \caption{Complete CSG after observation-level adjudication (R4).
    The Critic adds two purple priority edges from the exact Shanghai club
    observation O18 to the generic Beijing retrievals O15 and O16.  These are
    observation-level priority judgments: exact name, independent
    geographic agreement, and query specificity make O18 more discriminative
    than either generic result.  The two supports of H9 are consequently
    suppressed; no support survives, so H9 changes from weakened to rejected.
    The \textsc{Conflict} closes while the regional \textsc{Tie}
    remains.}
    \label{fig:case-csg-conflict}
\end{figure}

\subsection{R5: Hypothesis-level Resolution and Verdict Return}
\label{app:case-final}

\clearpage
\begin{figure}[!htbp]
    \centering
    \casecsgfigure{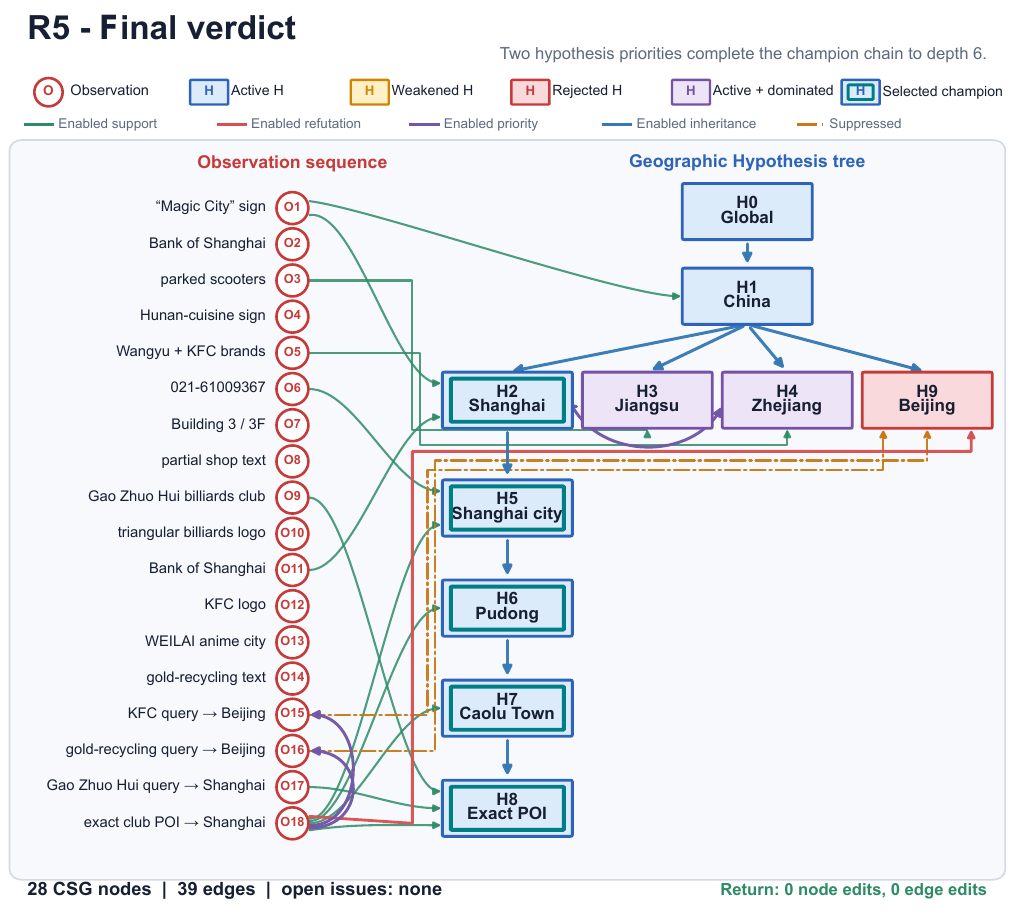}
    \caption{Complete final CSG after peer resolution (R5).  The Critic adds
    hypothesis-level priority edges \(H2\succ_H H3\) and
    \(H2\succ_H H4\), induced by the Shanghai-specific ``Magic City'' cue and
    corroborated by 021, Bank of Shanghai, and the exact POI branch.  H3 and
    H4 remain active (their supports are not refuted) but become dominated,
    whereas H2 is the unique regional champion.  H5--H8 are the unique
    descendants at depths 3--6, so the champion chain reaches the target
    depth.  No issue remains.  The subsequent deterministic return makes no
    node or edge edit and serializes the H0--H1--H2--H5--H6--H7--H8 chain,
    its strongest visual supports, and the exact POI
    coordinate.}
    \label{fig:case-csg-final}
\end{figure}

With the Beijing conflict closed, the \textsc{Tie} becomes the
highest-priority issue.  A second \texttt{ask\_critic} dispatch compares the
regional peers.  The Critic adds \(H2\succ_H H3\) and
\(H2\succ_H H4\), with O1 (``Magic City'') recorded as the inducing
observation.  The written judgments are consistent with the independent 021
number, Bank of Shanghai sign, and exact Shanghai POI.  These are
hypothesis-level priorities, not new refutations.

Figure~\ref{fig:case-csg-final} distinguishes hypothesis status from
champion standing.  H3 and H4
remain \emph{active}: neither candidate has lost all support or acquired an
unsuppressed refutation.  They are nevertheless marked dominated by H2 and no
longer block a unique champion.  Reading only the status field would
incorrectly conclude that the final state is still tied; champion selection
must also read the hypothesis-priority closure.

After the two new edges, the graph has 28 CSG nodes, 39 edges, and no open
issue.  H5--H8 are the sole active children at depths 3--6, so the champion
chain H0--H1--H2--H5--H6--H7--H8 reaches \(D_{\mathrm{tgt}}=6\).  Under the
main paper's termination rule, \(\mathcal{I}(G_t)=\varnothing\) ends the loop.
The return step does not add visual evidence or repair the graph; it serializes
the champion chain and coordinate source.  The output names China, Shanghai
at the provincial and city levels, Pudong, Caolu Town, and the exact Hengyue
Rongxin Plaza listing.  Its evidence summary contains
three strong supports: the Gao-Zhuo-Hui storefront text, the 021 telephone
number, and Bank of Shanghai.

\subsection{Interpretive Scope}
\label{app:case-scope}

The recorded trajectory demonstrates the intended division of labor.
The Scout adds atomic observations without evaluating candidates.  The Locator creates
and refines hypotheses, invokes external tools, and asserts support,
refutation, and inheritance relations.  The Critic makes only the four
pairwise priority judgments required by diagnosed
issues.  The deterministic engine, not an Agent, recomputes statuses,
champions, and open issues after each edit.  The Supervisor chooses only from
the legal routes exposed by that diagnosis. Every change that matters to the
verdict is identifiable in the resulting graph delta, and the final coordinate
is verified to 0.20\,km against ground truth.

\paragraph{Target depth and hierarchy.}
The main paper uses \(D_{\mathrm{tgt}}=6\).  The case-study chain is
country (depth~1), Shanghai at the provincial level (depth~2), Shanghai at the
city level (depth~3), Pudong (depth~4), Caolu Town (depth~5), and the exact POI
(depth~6).  A municipality repeats the same place name at depths 2 and 3, but
the nodes remain distinct.  The Locator may commit depths 3--6 in one
dispatch; the CSG still records one hypothesis per depth.

\FloatBarrier
\section{Implementation Contracts}
\label{app:implementation-contracts}

Structured outputs are parsed and validated in \path{osint_agents/agents/langchain_supervisor_agent.py} together with the role-specific agent modules under \path{osint_agents/agents/}; graph-edit records are defined in \path{osint_agents/graph/edits.py} and converted to CSG nodes and edges by \path{osint_agents/graph/adapters.py}. The concrete callable registry is defined in \path{osint_agents/tools/langchain_tools.py}; role-specific exposure is assembled by \path{osint_agents/agents/langchain_supervisor_agent.py}, including \texttt{\_geo\_tools\_for\_bootstrap} and the slice/locator constructors. This section documents the behavioral contract of the released control path rather than the run-specific parameter values, ablation toggles, or dataset-isolation conditions, which are documented in Additional Results, Benchmark Documentation, and Experimental Reproduction Details.
\paragraph{Implementation-to-paper map.}
Table~\ref{tab:implementation-map}gives the canonical cross-reference from
Algorithm~1 to the released implementation.

\begin{table}[htbp]
\centering
\footnotesize
\setlength{\tabcolsep}{4pt}
\begin{tabular}{@{}p{0.17\textwidth}p{0.20\textwidth}p{0.52\textwidth}@{}}
\toprule
Operation & Paper location & Implementation entry point \\
\midrule
Detector-assisted slicing &
Sec.\ 3.2 and Algorithm~1 initialization &
\path{agents/langchain_vision_agent.py} proposes detector boxes;
\path{tools/yolo_tools.py} loads YOLO and crops boxes;
\path{agents/langchain_supervisor_agent.py} \texttt{\_slice\_worker\_node} converts crop
analyses into atomic observations. \\
CSG construction and update &
Sec.\ 3.3 &
\path{graph/adapters.py} converts validated agent records;
\path{graph/edits.py} \texttt{apply\_ops} applies typed edits; and
\path{graph/engine.py} \texttt{analyze} recomputes derived state after each edit. \\
Open-issue detection &
Sec.\ 3.4 &
\path{graph/engine.py} implements \textsc{Cycle}, \textsc{Conflict},
\textsc{Tie}, and \textsc{Refine}. \\
Issue/action selection &
Algorithm~1 dispatch &
\path{agents/csg_issue_agent.py} \texttt{select\_issue} prioritizes the issue;
\path{agents/csg_issue_agent.py} \texttt{step} constructs the legal set and obtains the
Supervisor choice; \path{graph/planner.py} \texttt{plan} is the deterministic planner
used by the corresponding control path. \\
Semantic edge audit &
Sec.\ 3.4 adjudication &
\path{agents/supervisor_runner.py} \texttt{\_audit\_candidates\_for\_round} builds the
typed audit pool; a validated \texttt{commit\_decision} is applied through
\path{graph/edits.py}. \\
Stopping and finalization &
Sec.\ 3.4 and Algorithm~1 return &
\path{graph/engine.py} \texttt{\_convergence} derives \texttt{should\_stop};
\path{agents/supervisor_runner.py} \texttt{run} enforces \(T_{\max}\), prohibits
premature finalization, and invokes \path{agents/langchain_supervisor_agent.py}
\texttt{\_finalize\_node}. \\
\bottomrule
\end{tabular}
\caption{Mapping between the paper and the released implementation. Paths are
relative to \path{osint_agents/}.}
\label{tab:implementation-map}
\end{table}

\paragraph{Legal-action and closure semantics.}
Table~\ref{tab:legal-actions} makes explicit the control behavior that is
compressed in Algorithm~1.  Detection and legal-route construction are
deterministic; the LLM Supervisor chooses only among the listed executable
routes, and the role named in the last column instantiates the chosen route.

\begin{table}[H]
\centering
\small
\setlength{\tabcolsep}{3pt}
\begin{tabular}{@{}L{0.10\textwidth}L{0.31\textwidth}L{0.35\textwidth}L{0.13\textwidth}@{}}
\toprule
Condition & Executable route families & Closure condition & Executing role \\
\midrule
\textsc{Cycle} &
Compare the implicated priority judgments; retract one active priority edge. &
No directed cycle remains in either enabled priority relation. &
Critic \\
\textsc{Conflict} &
Gather discriminative evidence, compare supporter/refuter pairs, retract an
invalid edge, commit a justified priority judgment, or record a degraded
decision through \texttt{commit\_decision}. &
The hypothesis becomes active or rejected; no enabled unsuppressed refutation
remains against a surviving support. &
Locator/\allowbreak Critic/\allowbreak Supervisor commit \\
\textsc{Tie} &
Inspect a targeted slice, perform geographic synthesis or grounding, compare
peer hypotheses, or accept residual ambiguity after the configured no-progress
guard. &
The peer group has a unique active champion, or the ambiguity is explicitly
recorded and the output is flagged. &
Scout/\allowbreak Locator/\allowbreak Critic/\allowbreak Supervisor commit \\
\textsc{Refine} &
Propose a supported child, ground a finer location, or accept a depth shortfall
after repeated no-progress attempts. &
The champion reaches the configured target, gains a non-rejected child, or a
depth shortfall is explicitly recorded. &
Locator/\allowbreak Supervisor commit \\
\textsc{Audit} &
Revalidate a node or edge; deactivate a malformed, shared, or
non-discriminative assertion. &
The selected audit item is validated or disabled.  Audit is auxiliary and does
not itself define verdict readiness. &
Supervisor \\
Finalize &
Return the current champion and coordinate source after the convergence or
budget guard fires. &
Exactly one finalization record is produced; only an empty-issue finalization
is classified as a verdict. &
Deterministic guard/Validation \\
\bottomrule
\end{tabular}
\caption{Issue-to-action semantics in the released control path.}
\label{tab:legal-actions}
\end{table}

\paragraph{Stage-level role interfaces.}
Table~\ref{tab:stage-io} states what each stage actually receives and emits.
Initial detector slicing is candidate-independent, and the Slice worker emits
observation-layer outputs. Later targeted Slice calls use the current issue as
context while preserving the same observation-only output contract.

\begingroup
\small
\setlength{\tabcolsep}{2.5pt}
\setlength{\LTleft}{0pt}
\setlength{\LTright}{0pt}
\begin{longtable}{@{}L{0.13\textwidth}L{0.22\textwidth}L{0.12\textwidth}L{0.26\textwidth}L{0.19\textwidth}@{}}
\toprule
Stage/actor & Inputs visible to the actor & Candidate visibility & Required output & Downstream effect \\
\midrule
\endfirsthead
\toprule
Stage/actor & Inputs visible to the actor & Candidate visibility & Required output & Downstream effect \\
\midrule
\endhead
\midrule
\multicolumn{5}{r@{}}{\small\itshape Continued on next page.} \\
\endfoot
\bottomrule
\endlastfoot
Vision segmentation &
Original image; detector and crop/inspection tools &
No candidate or CSG input &
\texttt{semantic\_parts}/\texttt{segments}: identifier, keyword, bounding box,
and real crop path &
Creates Slice nodes; no geographic hypothesis or support/refutation edge. \\
Bootstrap Supervisor &
Empty/initial graph snapshot, available workers, legal and preferred routes,
budget memory &
No candidate exists initially &
One legal route, rationale, targets, and \texttt{stop} flag &
Dispatches the initial \texttt{geo\_bootstrap}/\allowbreak\texttt{geo\_synthesis}
bootstrap-stage geographic worker path; does not itself edit geographic
evidence. \\
Geo bootstrap worker (initial) &
Original image, initial semantic segments, role tools, global task constraint &
No seeded geographic candidate list in the bootstrap call &
Shared \texttt{bootstrap\_observations} followed by 3--5 province-level
\texttt{region\_bundles} &
Projects coarse hypotheses and their provenance-linked observation edges into
the CSG. \\
Slice observation collection &
One selected crop (or holistic image in C1), its identifier/keyword, prior
clues, issue guidance, current bundles as context, and allowed tools &
Yes, but explicitly context-only &
\texttt{segment\_id}, \texttt{keyword}, \texttt{semantic\_clues},
\texttt{entity\_mentions}, and \texttt{grounding\_hints}; candidate evaluation
fields are forbidden &
Adds atomic observations and grounding requests; it does not choose a winning
region. \\
Geo synthesis/Locator &
Current candidates, accumulated slice evidence, evidence pack, target/parent
hypothesis identifiers, image context, and geographic tools &
Yes, explicitly &
Refined hypotheses, grounded facts, discovered candidates, evidence links,
location fields, and synthesis notes &
Adds/refines hypotheses and Support/Refute edges; may introduce a grounded
rival. \\
Critic &
One scoped observation or hypothesis comparison, implicated subgraph,
justifications, issue type, and legal comparison contract &
Yes, only the scoped alternatives &
Observation verdict \texttt{support}/\texttt{refute}/\texttt{tie}, or
hypothesis verdict A/B/\texttt{tie}, with a short rationale &
Creates a typed priority judgment or records a tie. \\
Supervisor (subsequent) &
Summarized graph snapshot, ranked hypotheses, open issues, memory,
legal/preferred actions, and trimmed Audit candidates &
Yes, graph-wide summary &
Exactly one legal \texttt{route\_action}, rationale, target IDs, optional
commit operation, and stop flag &
Chooses the next route only; schema and legality validation reject an
out-of-menu action. \\
Finalize/\allowbreak Validation &
Committed/champion branch, surviving hypotheses, evidence, graph status, and
coordinate source &
Yes, final surviving set &
\texttt{final\_location}, coordinate, evidence summary, and
validation/termination record &
Produces one scored prediction; finalization does not add new visual evidence. \\
\end{longtable}
\addtocounter{table}{-1}
\refstepcounter{table}
\captionof*{table}{\textbf{Table \thetable:} Actual stage interfaces in the reported CSG control path. Candidate
visibility distinguishes input blindness from an observation-only output
contract.}
\label{tab:stage-io}
\endgroup

\paragraph{Representative runtime-contract fragments.}
Table~\ref{tab:payload-fragments} transcribes exact field names and retained
values from the Shanghai case-study run used below. Long arrays and prose are
truncated only where shown by an ellipsis.

\begin{table}[H]
\centering
\small
\setlength{\tabcolsep}{3pt}
\begin{tabular}{@{}L{0.17\textwidth}L{0.76\textwidth}@{}}
\toprule
Record & Representative runtime fragment \\
\midrule
Vision segmentation output &
\texttt{id="part\_01";
keyword="restaurant\_signage\_hunan\_cuisine";}\par
\texttt{bbox=[1750,850,2650,1050]; scene\_layer="midground";}\par
\texttt{applied\_tools=["slice\_analysis","pass:slice",}\allowbreak
\texttt{"intent:explore\_gap"]}. \\
Bootstrap Supervisor legal menu &
\texttt{round=1; issue\_key=null; agenda\_phase="bootstrap";}\par
\texttt{legal\_actions=["geo\_bootstrap","finalize"];}\par
\texttt{preferred\_actions=["geo\_bootstrap",}\allowbreak
\texttt{"finalize"];}\par
\texttt{success\_criteria="bootstrap the graph with initial hypotheses"}.
\\
Bootstrap route selection &
\texttt{route\_action="geo\_bootstrap"; chosen\_action="geo\_bootstrap";
chosen\_by="llm"; capability="generate"; strategy="initial\_bootstrap";
worker\_request.worker="geo"; worker\_request.query.mode="initial";
stop=false}. \\
Geo bootstrap output &
\texttt{region\_bundles[0].id="rb\_0"; granularity="L2";
admin\_chain=[China, Shanghai]; confidence\_band="high";
reason.summary="Strong evidence points to Shanghai Municipality.";
reason.evidence\_list=["so\_0: 'Magic City' signage",
"so\_1: Bank of Shanghai branch"]}. \\
Slice observation output &
\texttt{segment\_id="part\_01"; semantic\_clues[0].observation=
"Sign displays a landline number beginning with the 021 area code.";
semantic\_clues[0].strength="strong";
entity\_mentions[0]=\{type:"phone\_number",text:"021 area code"\};
grounding\_hints[0].query\_text="021 area code"}. \\
CSG projection &
\texttt{id="rb\_0"; geo\_path=[China, Shanghai]; phase="geo\_bootstrap";
status="ACTIVE"; created\_round=1;
supporting\_evidence[0].segment\_id="\_\_geo\_bootstrap\_\_"}. \\
Finalization output &
\texttt{route\_action="finalize";
location=[China, Shanghai, Pudong, Caolu Town, exact listing];
evidence\_summary.supporting\_count=3;
evidence\_summary.strong\_supporting\_count=3}; the retained evidence includes
the exact POI sign, the 021 area-code cue, and Bank of Shanghai signage. \\
\bottomrule
\end{tabular}
\caption{Representative runtime payload fragments from image
\path{1774182095744_be8d134b3aa74371a1463bb4aba86852_0}. These are data
examples, not additional prompt instructions.}
\label{tab:payload-fragments}
\end{table}

\FloatBarrier
\section{Experimental Reproduction Details}
\label{app:reproduction}

\paragraph{Final configuration and model selection.}
Each reported table contains one final prediction for every image in its fixed
evaluation set. GeoVerdict uses five detector-assisted regions per image,
proposed by the off-the-shelf Ultralytics YOLOv8n checkpoint
\path{yolov8n.pt} under Ultralytics 8.4.92, a maximum of 10 reasoning rounds,
temperature 0, top-\(p=0.8\), disabled hidden thinking, and at most 16,000
generated tokens per backbone call. The only region-budget values tried were
\(K\in\{3,5,7\}\). The final
\(K=5\) setting was selected because it had the lowest mean and median
geodesic error (281.37\,km and 98.65\,km). Missing or invalid
predictions remain in the fixed denominator and count as misses.

The complete \(K\)-sweep confirms the robustness of the comparison:
\(K=3,5,7\) respectively obtain
Acc@\(\{1,25,200,750,2500\}\) of
\(\{4.50,29.75,57.00,83.25,99.75\}\),
\(\{5.75,36.50,61.75,89.25,100.00\}\), and
\(\{4.25,30.50,58.25,84.00,99.50\}\) percent. Even the worst value across the
three settings exceeds both direct Qwen
\(\{0.50,21.75,40.75,70.50,99.25\}\) and GeoVista
\(\{1.75,27.75,48.25,68.50,92.50\}\) at every threshold.

\paragraph{Complete main-configuration parameters.}
Tables~\ref{tab:hyperparameters-method} and
\ref{tab:hyperparameters-runtime} consolidate the effective main configuration
that is otherwise distributed across constructors, environment-backed
constants, tool registries, and the saved replay configuration. ``Fixed''
means fixed before benchmark inference. Environment variables shown in the
source column are configuration hooks, and the saved representative run
confirms
\texttt{max\_rounds=10} and \texttt{target\_depth=6}.

\begingroup
\normalsize
\renewcommand{\arraystretch}{1.08}
\setlength{\tabcolsep}{3pt}
\begin{longtable}{@{}L{0.16\textwidth}L{0.18\textwidth}L{0.25\textwidth}L{0.33\textwidth}@{}}
\toprule
Parameter & Final main value & Development/status & Authoritative source \\
\midrule
\endfirsthead
\multicolumn{4}{@{}l}{\small\itshape Table~\thetable\ continued}\\
\toprule
Parameter & Final main value & Development/status & Authoritative source \\
\midrule
\endhead
\midrule
\multicolumn{4}{r@{}}{\small\itshape Continued on next page}\\
\endfoot
\bottomrule
\endlastfoot
Local evidence representation &
Detector semantic slicing &
Fixed; holistic full-image is the C1 ablation &
\path{agents/langchain_supervisor_agent.py}: \texttt{LOCAL\_\allowbreak EVIDENCE\_\allowbreak MODE\_\allowbreak DETECTOR\_\allowbreak SLICING}. \\
Evidential state &
CSG &
Fixed; chronological structured text is the state ablation &
\path{agents/langchain_supervisor_agent.py}: \texttt{EVIDENTIAL\_STATE\_MODE\_CSG}. \\
Hierarchy policy &
Revocable/\allowbreak backtracking &
Fixed; \texttt{no\_backtracking} is the C3 ablation &
\path{agents/langchain_supervisor_agent.py}: \texttt{HIERARCHICAL\_\allowbreak REASONING\_\allowbreak MODE\_\allowbreak REVOCABLE}. \\
External tools &
Full role-specific registry &
Fixed; empty registry is the no-tools ablation &
\path{agents/langchain_supervisor_agent.py} constructor and \path{tools/langchain_tools.py}. \\
Semantic Audit &
Enabled &
Fixed; disabled only in the dispatch ablation &
\path{agents/dispatch_modes.py}: \texttt{AUDIT\_MODE\_ENABLED}. \\
Supervisor policy &
LLM chooses from legal routes &
Fixed; uniform-random-legal uses seed 0 &
\path{agents/langchain_supervisor_agent.py} constructor and
\path{agents/csg_issue_agent.py}. \\
Detector-assisted region budget \(K\) &
5 &
Tried \(\{3,5,7\}\); selected by benchmark mean/median error &
\texttt{OSINT\_VISION\_TARGET\_PARTS}, default 5; selection sensitivity reported above. \\
Detector checkpoint/version &
\path{yolov8n.pt}; Ultralytics 8.4.92 &
Official pretrained YOLOv8n checkpoint; fixed &
\texttt{YOLO\_MODEL\_PATH=yolov8n.pt};
\path{tools/yolo_tools.py}; Ultralytics release \texttt{v8.4.92}.
\\
Detector inference/NMS &
\texttt{imgsz=640}; \texttt{conf=0.25}; \texttt{iou=0.7};
\texttt{max\_det=300}; \texttt{augment=False};
\texttt{agnostic\_nms=False} &
Inherited by the bare \texttt{yolo\_model(image\_path)} call; class-aware NMS
and no test-time augmentation &
\path{tools/yolo_tools.py}; official Ultralytics
\texttt{v8.4.92} \path{ultralytics/cfg/default.yaml}.
\\
Detector class filter &
None &
All classes returned by the loaded checkpoint; fixed by implementation &
\path{tools/yolo_tools.py}: iterates every returned box without a class filter. \\
Crop padding/merge &
Zero padding; no box merge &
Fixed by implementation &
\path{tools/yolo_tools.py}: clamps each \([x_1,y_1,x_2,y_2]\) to the image and
crops it directly. \\
Global slice cap &
No additional cap (\texttt{0}) &
Environment default; \(K\) controls the initial region budget &
\texttt{OSINT\_MAX\_SLICE\_SEGMENTS=0}. \\
Per-dispatch slice cap &
Compare: 2; targeted grounding: 2; untargeted grounding/collection: 3 &
Fixed phase rules &
\path{agents/langchain_supervisor_agent.py} \texttt{\_build\_slice\_execution\_plan}. \\
Critic comparison cap &
8 pairs per dispatch &
Environment default; fixed in reported run &
\texttt{OSINT\_CRITIC\_MAX\_PAIRS=8}. \\
\end{longtable}
\addtocounter{table}{-1}
\refstepcounter{table}
\captionof*{table}{\textbf{Table \thetable:} Main method, representation, detector, and worker-batch parameters. 
\(K\) was swept for model selection; the other values are fixed code or
library defaults unless explicitly marked otherwise.}
\label{tab:hyperparameters-method}
\endgroup

\begingroup
\normalsize
\renewcommand{\arraystretch}{1.08}
\setlength{\tabcolsep}{3pt}
\begin{longtable}{@{}L{0.16\textwidth}L{0.18\textwidth}L{0.25\textwidth}L{0.33\textwidth}@{}}
\toprule
Parameter & Final main value & Operational meaning & Authoritative source \\
\midrule
\endfirsthead
\multicolumn{4}{@{}l}{\small\itshape Table~\thetable\ continued}\\
\toprule
Parameter & Final main value & Operational meaning & Authoritative source \\
\midrule
\endhead
\midrule
\multicolumn{4}{r@{}}{\small\itshape Continued on next page}\\
\endfoot
\bottomrule
\endlastfoot
Worker-dispatch round budget &
10 &
Caps non-final worker dispatches; same-round commits and final validation do
not consume another dispatch &
\texttt{OSINT\_MAX\_GRAPH\_ROUNDS=10};
\path{agents/supervisor_runner.py}. \\
Issue reevaluation cap &
3 &
Exhausts repeated issue-specific routes before degraded handling &
\texttt{OSINT\_MAX\_ISSUE\_REEVALS=3};
\path{graph/engine.py}. \\
Issue priority &
Factual, Cycle, Peer Tie, Resolution &
Ascending priorities \(10,20,30,40\), then stable input order &
\path{agents/csg_issue_agent.py}: \texttt{ISSUE\_PRIORITY}. \\
Stagnation guard &
3 consecutive no-change rounds &
Forces a geographic-synthesis attempt &
\texttt{OSINT\_STAGNATION\_ROUNDS=3};
\path{graph/planner.py}. \\
Ambiguity/depth-shortfall gate &
Round \(\geq4\), one prior synthesis, and degraded no-progress state &
No progress means at least four repeats or at least two attempted routes &
\texttt{OSINT\_\allowbreak MIN\_\allowbreak ROUNDS\_\allowbreak BEFORE\_\allowbreak AMBIGUITY=4};
\path{agents/csg_issue_agent.py}. \\
Audit candidate budgets &
14 edges, 10 nodes; 5 of each exposed in the trimmed LLM payload &
Score-descending, identifier tie-break &
\path{agents/supervisor_runner.py} \texttt{\_build\_audit\_candidates} and
\path{agents/csg_issue_agent.py}. \\
LLM decoding &
Temperature 0; hidden thinking disabled &
Fixed across Vision, Supervisor, Scout/Locator, Critic, and Validation &
\path{utils/models.py} \texttt{\_materialize\_provider} and
\texttt{thinking\_disable\_params}. \\
Per-call output cap &
16,000 tokens for both backbones &
Fixed across the reported GeoVerdict configurations &
\path{utils/models.py} \texttt{thinking\_disable\_params}. \\
LLM concurrency/timeouts &
2 concurrent calls; 900\,s call and client timeouts &
Environment-backed fixed defaults &
\texttt{OSINT\_LLM\_MAX\_CONCURRENT=2},
\texttt{OSINT\_LLM\_CALL\_TIMEOUT=900}, and
\texttt{OSINT\_LLM\_CLIENT\_TIMEOUT=900}. \\
Transient-call retry &
Up to 6 attempts; 2\,s exponential backoff capped at 60\,s &
Only timeout, rate-limit, and retryable 5xx errors; permanent 4xx errors are
not retried &
\path{utils/llm_invoke.py}. \\
Task-level recovery retry &
3 retries; 15\,s exponential base delay &
Checkpoint-level retry after a recoverable run failure &
\path{BENCHMARK_RECOVERABLE_RETRIES=3} and
\path{BENCHMARK_RECOVERABLE_RETRY_DELAY_SEC=15}. \\
Graph/Vision recursion caps &
40/50 &
Hard safety limits for the outer LangGraph and VisionAgent subgraph &
\texttt{OSINT\_SUPERVISOR\_RECURSION=40};
\texttt{OSINT\_VISION\_AGENT\_RECURSION=50}. \\
Structured-output repair &
Deterministic JSON repair enabled; scoped recovery prompt on parse failure &
Closes truncated JSON and validates role-specific schemas before projection;
invalid graph edits are not applied &
\path{utils/json_utils.py}, \path{utils/region_bundle_utils.py}, and
\path{graph/edits.py}. \\
Search/tool limits &
Default one call per tool/round; Tavily and skill retrieval up to 3; web
results default 5 &
Registry limits plus tool defaults; duplicate identical calls capped by the
tool wrapper &
\path{tools/langchain_tools.py}, \path{tools/tavily_tools.py}, and
\path{tools/baidu_search_tools.py}. \\
Finalization &
Engine convergence or exhaustion of the 10-round budget &
Produces one final record; only empty-issue convergence is labeled a verdict &
\path{agents/supervisor_runner.py},
\path{agents/langchain_supervisor_agent.py}, and \path{graph/engine.py}. \\
\end{longtable}
\addtocounter{table}{-1}
\refstepcounter{table}
\captionof*{table}{\textbf{Table \thetable:} Control, decoding, retry, tool, and termination parameters for the
main configuration.}
\label{tab:hyperparameters-runtime}
\endgroup

\paragraph{External-baseline configurations.}
All baselines receive the same 400 full images with EXIF removed; image titles
and ground-truth fields are never supplied to inference.
Table~\ref{tab:baseline-settings} records the final evaluation configuration.
Public checkpoint identifiers are reported for reproducibility. The
accompanying code archive includes the direct-baseline harness, the lightweight
GeoCLIP wrapper, and the third-party baseline configuration manifest in
\path{baseline/README.md}. Third-party implementations are reproduced from
their official public repositories at the commits/checkpoints listed there.

\begin{table}[htbp]
\centering
\small
\setlength{\tabcolsep}{2.5pt}
\begin{tabular}{@{}L{0.12\textwidth}L{0.22\textwidth}L{0.61\textwidth}@{}}
\toprule
Method & Checkpoint/backbone & Final inference and preprocessing settings \\
\midrule
GeoCLIP &
Official GeoCLIP pretrained model &
\path{baseline/run_geoclip.py}; one unaugmented full image; official
preprocessing; \texttt{top\_k=1}; the first coordinate is scored. \\
Geo-R &
\texttt{Geo-R1-3B-GRPO-}\allowbreak\texttt{REC-10shot}, with the original
\texttt{Qwen2.5-VL-3B-Instruct} processor &
Official Geo-R1 repository listed in \path{baseline/README.md}; batch size 1;
384 new tokens; deterministic decoding (\texttt{do\_sample} false);
temperature 0.2 is inactive; attention implementation selected automatically;
dataset title disabled; JSON output. \\
GeoReasoner &
\texttt{Qwen-VL-Chat} plus released \texttt{train\_reason} and
\texttt{train\_loc} LoRA adapters &
Official GeoReasoner repository listed in \path{baseline/README.md}; one full image; official
\texttt{model.chat} generation configuration; no history; fixed
country/city/reasons JSON prompt; CUDA device map. \\
GLOBE &
\texttt{globe-project/}\allowbreak\texttt{GLOBE-Qwen2.5VL-7B} &
vLLM 0.8.5; one full image; chain-of-thought prompt; temperature 0.6;
512 generated tokens; maximum context 8,096; official GLOBE evaluation script
listed in \path{baseline/README.md} with \texttt{--use\_cot}. \\
SpotAgent &
Official SpotAgent Qwen2.5-VL-7B checkpoint &
Official SpotAgent repository listed in \path{baseline/README.md}; maximum six model rounds;
one tool call per round; crop/zoom, Tavily basic web search (general topic,
no synthesized answer, at most 10 results), and Google Maps geocoding enabled;
temperature 0.2 and 4,096 generated tokens; final country, city, latitude, and
longitude parsed from \texttt{<answer>}. \\
GeoVista &
\texttt{LibraTree/}\allowbreak\texttt{GeoVista-RL-12k-7B} &
vLLM, 32,768-token context, temperature 0.7, 2,048 generated tokens;
maximum six rounds, five crop calls, and two Tavily search calls; maximum input
area \(2048\times1024\) pixels; official Qwen chat template; final answer
geocoded when necessary. \\
GeoSearch &
Official \texttt{tduongvn/GeoSearch} checkpoint, OSV-5M FAISS index, and
Gemini 2.0 Flash &
Official pipeline with five diversification runs and five web results per
prompt; Google Lens/SerpAPI reverse-image evidence; SuperPoint--LightGlue
matching followed by confidence gating; Nominatim geocoding with Gemini
fallback; Gemini temperature 1.0; filtering threshold 0.21. \\
\bottomrule
\end{tabular}
\caption{Final settings for the dedicated external baselines. No training or
test-time adaptation is performed on GeoVerdict-Bench. Provider credentials,
host paths, and secrets are intentionally omitted.}
\label{tab:baseline-settings}
\end{table}

The zero-shot direct-VLM rows use the prompt above through
\path{baseline/baseline_vlm.py}. The model identifiers are exactly those shown
in the main-results table; each receives a single image and produces one
prediction. No image resizing is performed unless required by the provider;
images larger than the provider payload limit are JPEG-reencoded without
cropping. Invalid JSON or coordinates outside valid latitude/longitude ranges are
retried by the evaluation harness, and any unresolved prediction is a miss in
the fixed denominator.

\paragraph{Distance, coordinate, and post-processing protocol.}
All primary benchmark and direct-baseline distances are great-circle Haversine
distances in kilometres with Earth radius \(R=6371.0\) and latitude and
longitude. A prediction is correct at threshold \(\tau\) when
\(d_{\mathrm{hav}}\leq\tau\). No administrative label participates in this
threshold score. Coordinate outputs are scored directly; textual location
outputs are converted to coordinates through the common deterministic
geocoding protocol before evaluation.

\paragraph{Randomness and statistics.}
The GeoVerdict-Bench evaluation order and membership are fixed. MAPBench-V2
sampling uses seed 0 as documented above. At each threshold, correctness is a
paired binary outcome on the fixed image set. We report the accuracy difference
in percentage points, a paired percentile-bootstrap 95\% confidence interval
(20,000 image-level resamples), and the two-sided exact McNemar test. Missing or
invalid predictions count as incorrect before pairing. Holm correction controls
family-wise error separately for (i) the ten GeoVerdict--direct tests on the two
backbones, (ii) the five GeoVerdict-Qwen--GeoVista tests, and (iii) the ten
GeoVerdict--direct transfer tests. This family definition keeps the external
baseline comparison from retroactively changing the pre-specified
same-backbone family.

Table~\ref{tab:paired-primary} gives all primary-benchmark paired tests for the
two comparisons on which the paper's principal improvement claims rest.
\(G\)-only and \(B\)-only are the discordant counts for GeoVerdict and the
named baseline. The GeoVista results are computed from the archived 400
per-image predictions.

The raw-error sign test in the main paper operates on all 400 Qwen pairs
(314 improved, 86 worsened, no ties; two-sided
\(p=1.36{\times}10^{-31}\)). The issue-burden confidence intervals use
nonparametric bootstrap resampling with fixed per-quartile seeds \(17+q\),
where \(q\in\{0,1,2,3\}\).

\paragraph{Software and hardware record.}
The formal experiments were orchestrated on one Windows 10 Pro 64-bit host
(build 19045) with an Intel Core i5-13600KF CPU, 32\,GiB host memory, and one
NVIDIA GeForce RTX 4060 Ti GPU. Experiments used Python 3.11.7, PyTorch 2.5.1
with CUDA 12.1, torchvision 0.20.1, and transformers 4.45.2; the complete
environment is recorded in \texttt{requirements.txt}.

\begin{table}[H]
\centering
\setlength{\tabcolsep}{0pt}
\begin{tabular*}{\textwidth}{@{\extracolsep{\fill}}llrrrrl@{}}
\toprule
GeoVerdict backbone & Baseline & \(\tau\) (km) &
\(\Delta\) (points) & \(G\)-only & \(B\)-only &
95\% CI; Holm \(p\) \\
\midrule
Qwen & Direct Qwen & 1    & 5.25  & 22 & 1  & [3.00, 7.50]; \(2.29{\times}10^{-5}\) \\
     &             & 25   & 14.75 & 74 & 15 & [10.50, 19.25]; \(9.21{\times}10^{-10}\) \\
     &             & 200  & 21.00 & 93 & 9  & [16.50, 25.50]; \(9.98{\times}10^{-18}\) \\
     &             & 750  & 18.75 & 83 & 8  & [14.50, 23.00]; \(6.82{\times}10^{-16}\) \\
     &             & 2500 & 0.75  & 3  & 0  & [0.00, 1.75]; \(0.500\) \\
\addlinespace
Doubao & Direct Doubao & 1    & 6.25  & 31 & 6  & [3.50, 9.25]; \(1.24{\times}10^{-4}\) \\
       &               & 25   & 15.25 & 70 & 9  & [11.25, 19.50]; \(6.22{\times}10^{-12}\) \\
       &               & 200  & 15.25 & 73 & 12 & [11.00, 19.75]; \(5.66{\times}10^{-11}\) \\
       &               & 750  & 10.00 & 45 & 5  & [6.75, 13.50]; \(2.10{\times}10^{-8}\) \\
       &               & 2500 & 0.00  & 1  & 1  & [-0.75, 0.75]; \(1.000\) \\
\addlinespace
Qwen & GeoVista & 1    & 4.00  & 22 & 6  & [1.50, 6.75]; \(0.00372\) \\
     &          & 25   & 8.75  & 65 & 30 & [4.00, 13.50]; \(0.000850\) \\
     &          & 200  & 13.50 & 91 & 37 & [8.25, 19.00]; \(6.02{\times}10^{-6}\) \\
     &          & 750  & 20.75 & 98 & 15 & [16.00, 25.75]; \(2.05{\times}10^{-15}\) \\
     &          & 2500 & 7.50  & 30 & 0  & [5.00, 10.25]; \(7.45{\times}10^{-9}\) \\
\bottomrule
\end{tabular*}
\caption{Paired tests on GeoVerdict-Bench (\(N=400\)). Positive differences
favor GeoVerdict. Confidence intervals are paired percentile-bootstrap
intervals; \(p\)-values are two-sided exact McNemar values after Holm
correction within the families stated in the text.}
\label{tab:paired-primary}
\end{table}

\ifdefined\CaseStudyOnly
    \clearpage
    \enddocument
\fi